\documentclass[11pt,a4]{article}

\usepackage[USenglish]{babel}
\usepackage[utf8]{inputenc}
\usepackage[T1]{fontenc}
\usepackage[inline]{enumitem}
\usepackage{xspace}
\usepackage{amsmath}
\usepackage{amsthm}
\usepackage{amssymb}
\usepackage{stmaryrd}
\usepackage{xcolor}
\usepackage[colorlinks=True,
            citecolor=blue,
            urlcolor=violet,
            linkcolor=purple]{hyperref}
\usepackage{doi}
\usepackage[nameinlink, capitalize]{cleveref}
\usepackage[style=alphabetic, maxnames=99]{biblatex}
\usepackage{tikz}
\usepackage{pgfplots}
\usepackage{tcolorbox}
\usepackage{manyfoot}
\usepackage{algorithm}
\usepackage{algorithmicx}
\usepackage{algpseudocode}
\usepackage[textwidth=140mm,
			textheight=222mm,
			top=25truemm,
			bottom=25truemm,
			left=30truemm,
			right=30truemm]{geometry}
\usepackage{titling}

\usetikzlibrary{plotmarks}
\usepgfplotslibrary{fillbetween}
\pgfplotsset{compat=1.16}

\tcbuselibrary{breakable}
\tcbuselibrary{skins}

\crefname{lemma}{Lemma}{Lemmata}
\crefname{figure}{Figure}{Figures}

\newcommand{\email}[1]{\href{mailto:#1}{\nolinkurl{#1}}}

\providecommand{\keywords}[1]
{
  \small
  \begin{description}
  	\item [Keywords:] #1
  \end{description}
}

\newtheorem{theorem}{Theorem}
\theoremstyle{plain}
\newtheorem{lemma}[theorem]{Lemma}
\newtheorem{corollary}[theorem]{Corollary}
\newtheorem{proposition}[theorem]{Proposition}
\theoremstyle{definition}
\newtheorem{definition}[theorem]{Definition}
\newtheorem{example}[theorem]{Example}

\newcommand{\intrange}[2]{\llbracket #1, #2 \rrbracket}
\def\poly{{\mathrm{poly}}}
\def\Set{{\mathrm{Set}}}
\def\cl{{\mathrm{cl}}}

\def\cc#1{\mathtt{#1}}

\DeclareMathOperator{\TFNP}{\cc{TFNP}}

\DeclareMathOperator{\PPAD}{\cc{PPAD}}
\DeclareMathOperator{\PPA}{\cc{PPA}}

\def\problem#1{\textsc{#1}\xspace}

\def\EndofLine{\problem{End of Line}}
\def\Sperner{\problem{Sperner}}
\def\Imbalance{\problem{Imbalance}}

\def\Leaf{\problem{Leaf}}
\def\Odd{\problem{Odd}}
\def\AnotherIndependent{\problem{Another Independent Room on Parity-Uniform Complex}}
\def\AIRPUC{\problem{AIR-PUC}}
\def\AIRPM{\problem{AIR-WPM}}
\def\AnotherIndependentwithOrientation{\problem{Another Independent Room on Consistently Orientable Parity-Uniform Complex}}
\def\AIRCOPUC{\problem{AIR-COPUC}}
\def\AIRCOPM{\problem{AIR-OWPM}}
\title{
	On the Complexity of Generalizations of \Sperner
}

\author{
	Takashi Ishizuka\\
	National Institute of Technology, Kochi College \\
	\email{ishizuka@kochi-ct.ac.jp}
}

\begin{document}

\begin{titlepage}
	\clearpage

	\maketitle
	
	\begin{abstract}
		This paper investigates the computational complexity of generalizations of the well-known $\PPAD$-complete problem \Sperner.
        We focus on the computational aspects of Lov\'{a}sz's theorem, which is a matroid version of Sperner's lemma.
        This paper presents a further generalization of Lov\'{a}sz's theorem.
        We prove the existence of an independent simplex other than the given one on a parity-uniform complex when a matroid without loops is defined on its vertices. Here, a parity-uniform complex is a generalization of an Euler complex, a generalization of a weak pseudo-manifold.
        We show that the problem of finding another independent simplex whose existence is guaranteed by our generalized statement is $\PPA$-complete.
        If the parity-uniform complex has a consistent orientation, then the complexity of such a problem becomes to be $\PPAD$-complete.
	\end{abstract}
	
	
	\thispagestyle{empty}
\end{titlepage}

\section{Introduction}
\label{Sec:Introduction}
A search problem is a computational problem of finding a suitable solution for a given instance.
A search problem is said to be total if every instance always has at least one solution.
The complexity class $\TFNP$, introduced by \citeauthor{MP91} \cite{MP91}, is the set of all total search problems so that, for each candidate solution, its correctness can be verified efficiently.
\citeauthor{Pap94} \cite{Pap94} has introduced several subclasses of $\TFNP$ based on the well-known mathematical lemmata of the combinatorial existence principles.
The complexity classes $\PPA$ and $\PPAD$ are classes of total search problems whose existence of solutions are guaranteed by the handshaking lemma.
One of the well-known natural $\PPAD$-complete problems is the search problem whose existence of solutions is guaranteed by Sperner's lemma.

Consider a $d$-dimensional simplex with vertices $0, 1, \dots, d$ and its simplicial subdivision. Assume that every vertex of the simplicial subdivision is colored by an element in $\{ 0, 1, \dots, d \}$ such that if a vertex $v$ is on a facet $i_{1}, \dots, i_{d}$ of the simplex, the color of $v$ is in $\{ i_{1}, \dots, i_{d} \}$.
We call such a coloring on the boundary a Sperner coloring.
Sperner's lemma \cite{Sperner28} states that there exists at least one $d$-dimensional simplex of the simplicial subdivision whose vertices have pairwise distinct colors.
We call such a simplex a panchromatic simplex.

Sperner's lemma guarantees the existence of a panchromatic simplex.
However, no one knows how to find such a simplex ``efficiently.''
\citeauthor{Pap94} \cite{Pap94} has characterized the computational complexity of the problem, called $d$-\Sperner, of finding a panchromatic $d$-dimensional subsimplex on the simplicial subdivision of the $d$-simplex whose vertices are colored satisfying the Sperner coloring.
The problem $d$-\Sperner is the first natural problem that has been proven to be $\PPAD$ complete. Specifically, \citeauthor{Pap94} \cite{Pap94} has shown the $\PPAD$-completeness of $3$-\Sperner.
\citeauthor{CD09} \cite{CD09} have proven that $2$-\Sperner is $\PPAD$-complete.
It is a well-known application of the $\PPAD$-completeness of $2$-\Sperner that the computational complexity of the problem of finding a Nash equilibrium in a strategic-form game is $\PPAD$-complete even if it is a two player game \cite{CD09, DGP09, Pap94}.

Initially, the computational complexity of \Sperner has been investigated the settings in an orientable space. 
\citeauthor{Grigni01} \cite{Grigni01} has extended the results for the complexity of \Sperner into a non-orientable space.
The complexity of $2$-\Sperner on a non-orientable space (such as the M\"{o}bius band, the Klein bottle, and the projective plane) has also been proven to be $\PPA$-complete \cite{Grigni01, FISV06, DEFLQX21}.

This paper sheds light on the computational aspect of a generalization of Sperner's lemma, e.g., Lov\'{a}sz's theorem (see \cref{Th:LovaszTheorem}).
A matroid $(E, \mathcal{F})$ is a pair of a finite set $E$ and a family $\mathcal{F}$ of subsets of $E$ satisfying the following three conditions:
\begin{enumerate}
    \item $\emptyset \in \mathcal{F}$;
    \item $X \subseteq Y \in \mathcal{F} \implies X \in \mathcal{F}$; and 
    \item $X, Y \in \mathcal{F}, |X| > |Y| \implies \exists x \in X \setminus Y$ such that $Y \cup \{ x \} \in \mathcal{F}$.
\end{enumerate}
We call an element in $\mathcal{F}$ an independent set.
Specifically, an independent set $X$ is called a basis if it is maximal, i.e., there is no independent set $Y$ such that $X \subsetneq Y$.
We say that an element $e \in E$ is a loop if there is no independent set $X \in \mathcal{F}$ such that $e \in X$.

\begin{theorem}[\citeauthor{Lovasz80} \cite{Lovasz80}] \label{Th:LovaszTheorem}
    Let $K$ be a simplicial complex which is a $d$-dimensional manifold.
    Also assume a matroid of rank $d + 1$ that has no loops\footnote{\citeauthor{ARS15} \cite{ARS15} have pointed out an error in the the original statement by \citeauthor{Lovasz80} \cite{Lovasz80} and provided a counterexample to it. In order to guarantee the existence of another basis, we need an additional assumption that the matroid has no loops.} is defined on the set of vertices of $K$.
    If $K$ has a simplex whose vertices form a basis of the matroid, then there exists another one.
\end{theorem}

\noindent
In Sperner's Lemma, we can regard the coloring on the vertices as the partition matroids on them.
Thus, a subset $X$ of vertices is an independent set if and only if each pair of two vertices in $X$ has different colors.
Every panchromatic simplex is a basis of such a matroid.

In this paper, we introduce the new $\TFNP$ problems based on a generalization of Lov\'{a}sz's theorem.
The main obstacle of the problem formulation is how to handle a matroid in the problem.
There are several definitions of a matroid.
Because the original proof of \cref{Th:LovaszTheorem} by \citeauthor{Lovasz80} \cite{Lovasz80} relies on the properties of a rank function for a matroid, our formulation adapts the definition using a rank function.

For a finite set $E$, a function $r: 2^{E} \to \mathbb{Z}_{\ge 0}$ is said to be a rank function for a matroid on $E$ if the following conditions hold:
For every subset $X \subseteq E$, and for all elements $e_{0}$ and $e_{1}$ in $E$,
\begin{enumerate}
    \item $r(X) \le |X|$ (specifically, $r(\emptyset) = 0$);
    \item $r(X) \le r(X \cup \{ e_{0} \}) \le r(X) + 1$; and 
    \item $r(X \cup \{ e_{0} \}) = r(X \cup \{ e_{1} \}) = r(X) \implies r(X \cup \{ e_{0}, e_{1} \}) = r(X)$.
\end{enumerate}

Any $\TFNP$ problem can only verify local properties.
Usually, a function in a $\TFNP$ problem is given as a Boolean circuit that computes it.
We suppose that such a Boolean circuit has a size of a polynomial in the number of input and output bits.
Hence, we can only check the correctness of second and third conditions for any set with many polynomial elements.

We introduce a $k$-local rank function, where $k$ is a non-negative integer (see \cref{Def:LocalRankFunction}).
Note that a $k$-local rank function does not necessarily define a matroid. It merely guarantees that the function exhibits the properties of a matroid locally.
In \cref{Sec:Properties-LocalRankFunction}, we show several properties of a $k$-local rank function that help us to prove our generalization of  Lov\'{a}sz's theorem.

\begin{definition} \label{Def:LocalRankFunction}
    Let $E$ be a finite set; and let $k$ be a non-negative integer.
    A function $r: 2^{E} \to \mathbb{Z}_{\ge 0}$ is called a $k$-local rank function if the following three conditions hold:
    \begin{enumerate}[label = (\roman*)]
        \item For every subset $X \subseteq E$ with $|X| \le 2k+1$, $r(X) \le |X|$;
        \item for every subset $X \subseteq E$ with $|X| \le 2k$, and for each element $e \in E$, $r(X) \le r(X \cup \{ e \}) \le r(X) + 1$; and 
        \item for every subset $X \subseteq E$ with $|X| < 2k$, and for all two elements $e_{0}$ and $e_{1}$ in $E$, $r(X \cup \{ e_{0} \}) = r(X \cup \{ e_{1} \}) = r(X) \implies r(X \cup \{ e_{0}, e_{1} \}) = r(X)$.
    \end{enumerate}
    A subset $X$ of $E$ is said to be independent with respect to $r$ if $r(X) = |X|$.
\end{definition}

According to the original proof of \cref{Th:LovaszTheorem} by \citeauthor{Lovasz80} \cite{Lovasz80}, we are only interested in connectivity between simplices.
We relax the topological space, a manifold, to a parity-uniform complex (see \cref{Sec:PUCs} for details), which is a generalization of Euler complexes, a generalization of weak pseudo-manifolds.
Before formulating our $\TFNP$ problems, we prove a generalization of Lov\'{a}sz's theorem (see \cref{Th:GeneralTheorem}) that we replace a $d$-dimensional manifold, a rank function of a matroid with a $d$-dimensional parity-uniform complex and a $d$-local rank function, respectively.
The proof of \cref{Th:GeneralTheorem} can be found in \cref{Sec:GeneralizationLovaszTheorem}.

\begin{theorem} \label{Th:GeneralTheorem}
    Let $d$ be a positive integer; and let $\mathcal{C} = (V, \Sigma)$ be a $d$-dimensional parity-uniform complex.
    Assume that a $d$-local rank function $r$ is defined on the vertices in $V$ such that $r(X) > 0$ for every non-empty subset $X \subseteq V$.
    If $\mathcal{C}$ has an independent room $\sigma$ in $\Sigma$ with respect to $r$ such that, for some wall $f$ of $\sigma$, the number of other rooms in $\Sigma$ than $\sigma$ that has $f$ as its wall is odd, then there exists another independent room with respect to $r$.
\end{theorem}

We are ready to formulate a $\TFNP$ problem based on \cref{Th:GeneralTheorem}, a generalization of Lov\'{a}sz's theorem.
The problem, called $(d, \kappa)$-\AnotherIndependent, is informally defined as follows: 
Given a $d$-local rank function on vertices of a $d$-dimensional parity-uniform complex and a known independent room, find another independent room. Here, $d \ge 1$ and $\kappa \ge 2$ are constant parameters, and the parameter $\kappa$ bounds the maximum number of rooms that share the common wall.
The formal definition can be found in \cref{Sec:ProblemFormulation}.

We prove that the problem $(d, \kappa)$-\AnotherIndependent is $\PPA$-complete even if $d = 1$.
Also, we prove that if the given $d$-dimensional parity-uniform complex has a consistent orientation, then the problem becomes a $\PPAD$-complete problem.
These results are a natural generalization of the results shown in \cite{Pap94, CD09, DEFLQX21}.

\section{Preliminaries}
\label{Sec:Preliminaries}
We denote by $\mathbb{Z}$ and $\mathbb{Z}_{\ge 0}$ the sets of all integers and non-negative integers, respectively.
For each pair of two integers $a$ and $b$, we use $\intrange{a}{b} := \{ x \in \mathbb{Z} : a \le x \le b \}$ to represent the interval of integers between $a$ and $b$.

Let $X$ be a finite set. We denote by $|X|$ the number of elements in $X$.
In particular, $|\emptyset| = 0$.
We write $2^{X}$ for the family of all subsets of $X$.
For a positive integer $m$, a subset $x$ of $X$ is called an $m$-set and $m$-subset of if $|x| = m$ and $|x| \le m$, respectively.

Let $\{ 0, 1 \}^{*}$ denote the set of binary strings of a finite length.
For each string $x$ in $\{ 0, 1 \}^{*}$, we denote by $|x|$ by the length of $x$.
For each positive integer $n$, we write $\{ 0, 1 \}^{n}$ for the set of binary strings of length $n$.
In this paper, we denote $\prec_{lex}$ by the lexicographic order on $\{ 0, 1 \}^{n}$ for each positive integer $n$.

\paragraph{Set Notations}
The total search problems that we consider in this paper involve Boolean circuits whose input and output are interpreted as a set. We use the $\Set$ notation introduced by \cite{Hollender21}.
For a set $X$ and a non-negative integer $k$, we denote by $\Set_{\le k}(X)$ the family of sets with at most $k$ elements in $X$.
As a Boolean circuit has a fixed number of input/output bits, we will fix the notation to encode $\Set_{\le k}(X)$ by $t$-bit strings for some positive integer $t$.
For each pair of non-negative integers $n$ and $m$, we represent the set $\{ x_{1}, x_{2}, \dots, x_{\ell} \} \subseteq \{ 0,1 \}^{n}$ by the string $x_{1} x_{2} \dots x_{\ell} 1 0^{(m - \ell) n} \in \{ 0, 1 \}^{mn + 1}$, where $\ell \le m$, and strings $x_{1}, x_{2}, \dots, x_{\ell}$ are sorted in increasing lexicographic order (i.e., $x_{1} \prec_{lex} x_{2} \prec_{lex} \cdots \prec_{lex} x_{\ell}$) and pairwise distinct. Thus, it is enough to take $t = mn + 1$.
It is easy to check, in polynomial time, whether a string in $\{ 0, 1 \}^{mn + 1}$ is a valid representation of a set. 
If a string in $\{ 0, 1 \}^{mn + 1}$ is an invalid representation of a set, then we interpret it as the empty set $\emptyset \subseteq \{ 0, 1 \}^{n}$.

\subsection{Parity-Uniform Complexes} \label{Sec:PUCs}
Let $d$ be a non-negative integer.
A $d$-\textit{simplex} is a set of $d+1$ distinct elements, called its \textit{vertices}.
A \textit{facet} of the $d$-simplex $\sigma$ is a subset of $\sigma$ consisting of exactly $d$ vertices, i.e., $\sigma \setminus \{ v \}$ for some $v$ in $\sigma$.

A $d$-dimensional \textit{parity-uniform complex} $\mathcal{C} := (V, \Sigma)$ (we call it a $d$-\textit{puc} for short) consists of a finite set $V$ of vertices and a finite set $\Sigma$ of $d$-simplies on $V$ such that, for every $d$-simplex $\sigma$ in $\Sigma$, the following two consitions hold:
\begin{enumerate}
    \item For each facet $f$ of $\sigma$, the number $| \{ \tau \in \Sigma \setminus \{ \sigma \} : f \subset \tau \} |$ is positive; and
    \item for each pair of two facets $f^{0}$ and $f^{1}$ of $\sigma$, the number $| \{ \tau \in \Sigma \setminus \{ \sigma \} : f^{0} \subset \tau \} | + | \tau \in \Sigma \setminus \{ \sigma \} : f^{1} \subset \tau \} |$ is positive even.
\end{enumerate}

\noindent
For any $d$-puc $\mathcal{C} = (V, \Sigma)$, we call a $d$-simplex in $\Sigma$ and its facet a room and its wall, respectively.

For a $d$-puc $\mathcal{C} = (V, \Sigma)$, we fix a strict total order $\prec$ on the vertices in $V$.
Unless otherwise stated, we write a room as $\sigma = \{ \sigma_{0}, \sigma_{1}, \dots, \sigma_{d} \}$, we assume that its vertices are listed in increasing order with respect to $\prec$ (i.e., $\sigma_{0} \prec \sigma_{1} \prec \cdots \prec \sigma_{d}$).
For a room $\sigma = \{ \sigma_{0}, \sigma_{1}, \dots, \sigma_{d} \}$, we denote by $\sigma_{-i}$ the facet $\sigma \setminus \{ \sigma_{i} \}$ for each $i \in \intrange{0}{d}$; and write $\sigma_{< j}$ for the subset $\{ \sigma_{0}, \sigma_{1}, \dots, \sigma_{j-1} \}$ for each $j \in \intrange{0}{d+1}$, where $\sigma_{< 0}$ is the empty set, and $\sigma_{< d+1} = \sigma$.
For each room $\sigma$ in $\Sigma$ and each vertex $v \in \sigma$, we denote by $\mathrm{pos}_{\prec}^{\sigma}(v)$ the number of vertices in $\sigma$ that are smaller than $\sigma_{i}$ with respect to the strict total order $\prec$, i.e., $\mathrm{pos}_{\prec}^{\sigma}(v) := | \{ s \in \sigma : s \prec v \}|$.
We omit the superscript $\sigma$ and/or the subscript $\prec$ when they are clear from the context; e.g., we write $\mathrm{pos}_{\sigma}(v)$ or $\mathrm{pos}(v)$ instead of $\mathrm{pos}_{\prec}^{\sigma}(v)$.

An \textit{orientation} of a $d$-puc $\mathcal{C} = (V, \Sigma)$ is a map
$o \colon \Sigma \to \{+1, -1\}$, and we write $o_{\tau}$ for $o(\tau)$.
For $\tau \in \Sigma$ and its wall $f = \tau \setminus \{v\}$, the orientation
induced on $f$ by $\tau$ is
$\mathrm{ind}(\tau, f) := o_{\tau} \cdot (-1)^{\mathrm{pos}_{\prec}^{\tau}(v)}$.
For $\sigma \in \Sigma$ and a facet $f$ of $\sigma$, let
\begin{align*}
  s^{\neq}(\sigma, f) &:= \{ \tau \in \Sigma \setminus \{\sigma\} :
      f \subset \tau,\ \mathrm{ind}(\tau, f) \neq \mathrm{ind}(\sigma, f) \}.
\end{align*}
An orientation $o$ is \textit{consistent} if $|s^{\neq}(\sigma, f^{0})| = |s^{\neq}(\sigma, f^{1})|$ for every $\sigma$ in $\Sigma$ and for each pair of two walls $f^{0}$ and $f^{1}$ of $\sigma$.
A $d$-puc $\mathcal{C} = (V, \Sigma)$ is said to be \textit{consistently orientable} if $\mathcal{C}$ has a consistent orientation $o \colon \Sigma \to \{ -1, +1 \}$.

\begin{example}[Euler Complexes \cite{Edmonds10}]
    A $d$-\textit{dimensional Euler complex} (also known as a $d$-\textit{oik}) $\mathcal{O} = (V, \Sigma)$ consists of a finite set $V$ of vertices and a finite set $\Sigma$ of rooms on $V$ such that for every room $\sigma$ in $\Sigma$, each facet of $\sigma$ is also a facet of an odd number of other rooms in $\Sigma$.
    By definition, it is not hard to see that every $d$-oik is a $d$-puc.   
\end{example}

\begin{example}[Weak Pseudo-Manifolds]
    A $d$-\textit{dimensional weak pseudo-manifold} $\mathcal{M} = (V, \Sigma)$ consists of finite set $V$ of vertices and a finite set $\Sigma$ of rooms on $V$ such that, for every room $\sigma$ in $\Sigma$ and each facet $\sigma_{-i}$ of $\sigma$, there is exactly one other room that has $\sigma_{-i}$ as its facet. 
    By definition, it is not hard to see that every $d$-weak pseudo-manifold is a $d$-oik, i.e., it is also a $d$-puc.

    A $d$-weak pseudo-manifold is said to be \textit{orientable} if there is an orientation $o \colon \Sigma \to \{ -1, +1 \}$ such that, for each pair of two distinct rooms $\sigma$ and $\tau$ in $\Sigma$, $\mathrm{ind}(\sigma, f) \neq \mathrm{ind}(\sigma, f)$, where $f$ is the shared facet by $\sigma$ and $\tau$.
    This implies that $|s^{\neq}(\sigma, f^{0})| = |s^{\neq}(\sigma, f^{1})|$ for each pair of two distinct facets $f^{0}$ and $f^{1}$ of any room $\sigma$ in $\Sigma$. Thus, an orientable $d$-weak pseudo-manifold is also a consistently orientable $d$-puc.
\end{example}

\subsection{Total Search Problem in $\mathtt{NP}$}
Let $R \in \{ 0, 1 \}^{*} \times \{ 0, 1 \}^{*}$ be a relation.
The search problem with respect to $R$ is defined as follows:
Given a string $x \in \{ 0, 1 \}^{*}$, find a string $y \in \{ 0, 1 \}^{*}$ such that $(x, y)$ is in $R$ if such a $y$ exists; otherwise, report ``No.''
For simplicity, we call the search problem with respect to $R$ the search problem $R$.
We say that a search problem $R$ is \textit{total} if for every $x$ in $\{ 0, 1 \}^{*}$, there exists at least one $y$ in $\{ 0, 1 \}^{*}$ such that $(x, y)$ belongs to $R$.

The complexity class $\TFNP$ is the set of all total search problems satisfying the following two conditions:
\begin{enumerate*}[label = (\roman*)]
    \item there is a polynomial $p: \mathbb{Z}_{\ge 0} \to \mathbb{Z}_{\ge 0}$ such that $|y| \le p(|x|)$ for every pair of strings $(x, y)$ in $R$; and
    \item for every pair of strings $(x, y)$ in $\{ 0, 1 \}^{*} \times \{ 0, 1 \}^{*}$, we can decide whether $(x, y)$ belongs to $R$ in polynomial time.
\end{enumerate*}

Let $R$ and $S$ be two total search problems.
A polynomial-time reduction from $R$ to $S$ is defined by two polynomial-time computable functions $f: \{ 0, 1 \}^{*} \to \{ 0, 1 \}^{*}$ and $g: \{ 0, 1 \}^{*} \times \{ 0, 1 \}^{*} \to \{ 0, 1 \}^{*}$ satisfying that
\[ (f(x), y) \in S \implies (x, g(x, y)) \in R. \]
Thus, the function $f$ maps an input $x$ of $R$ to the input $f(x)$ of $S$, and the other function $g$ maps a solution $y$ to the input $f(x)$ for the search problem $S$ to a solution $g(x, y)$ to the input $x$ for the search problem $R$.

Let $\mathcal{C}$ be a complexity class and $R$ be a total search problem.
We say that $R$ is $\mathcal{C}$-hard if there is a polynomial-time reduction from $S$ to $R$ for every search problem $S$ in $\mathcal{C}$.
The problem $R$ is said to be $\mathcal{C}$-complete if $R$ is $\mathcal{C}$-hard and belongs to the class $\mathcal{C}$.

\paragraph{Complexity classes $\PPA$ and $\PPAD$}
The complexity classes $\PPA$ (Polynomial Parity Argument) and $\PPAD$ (Polynomial Parity Argument for Digraph) are well-known $\TFNP$ subclasses introduced by \citeauthor{Pap94} \cite{Pap94}.

The complexity class $\PPA$ is defined as the set of all total search problems that are reducible to the search problem \Leaf (see \cref{Def:Leaf}) in polynomial time.
The totality of \Leaf follows from the fact that the number of nodes with degree $1$ is even for every graph whose nodes have degree at most two.

\begin{definition} \label{Def:Leaf}
    The problem \Leaf is defined as follows:
    Given a Boolean circuit $N: \{ 0, 1 \}^{n} \to \Set_{\le 2}(\{ 0, 1 \}^{n})$ and a known leaf $v^{*}$ in $\{ 0, 1 \}^{n}$ such that $|N(v^{*})| = 1$, find one of the following: 
    \begin{enumerate*}[label = (\roman*)]
        \item an unknown leaf $x$ in $\{ 0, 1 \}^{n} \setminus \{ v^{*} \}$ such that $|N(x)| = 1$; or
        \item a pair of nodes $x$ and $y$ in $\{ 0, 1 \}^{n}$ such that $x \in N(y)$ and $y \notin N(x)$.
    \end{enumerate*}
\end{definition}

The complexity class $\PPAD$ is the set of all total search problems that are reducible to the search problem $\EndofLine$ (see \cref{Def:EoL}).
Roughly speaking, the class $\PPAD$ is the digraph version of $\PPA$.

\begin{definition} \label{Def:EoL}
    The problem \EndofLine is defined as follows:
    Given two Boolean circuits $S, P: \{ 0, 1 \}^{n} \to \{ 0, 1 \}^{n}$ and a known source $v^{*}$ in $\{ 0, 1 \}^{n}$ such that $P(v^{*}) = v^{*} \neq S(v^{*})$, find one of the following:
    \begin{enumerate*}[label = (\arabic*)]
        \item a sink $x$ in $\{ 0, 1 \}^{*}$ such that $P(S(x)) \neq x$; or
        \item an unknown source $x \in \{ 0, 1 \}^{n} \setminus \{ v^{*} \}$ such that $S(P(x)) \neq x$.
    \end{enumerate*}
\end{definition}

\section{Problem Formulation and Main Results} \label{Sec:ProblemFormulation}
This section formally defines our $\TFNP$ problems based on \cref{Th:GeneralTheorem}.
Usually, we are unaware of how to enforce the satisfaction of global conditions for a $\TFNP$ problem; for example, conditions for the rank function.
To formulate a search problem based on \cref{Th:GeneralTheorem}, we introduce some violations of suitable conditions for parity-uniform complexes and local rank functions.

Let $d \ge 1$ and $\kappa \ge 2$ be constant integers, and let $n$ be a positive integer.
In our total search problems, each vertex is encoded as a binary string.
Let $\mathcal{V} := \{ 0, 1 \}^{n}$ be a set of vertices.
We fix a strict total order on $\mathcal{V}$ as a lexicographic order $\prec_{lex}$.
We use two functions $\Delta \colon \Set_{\le d+1}(\mathcal{V}) \to \intrange{-1}{+1}$ and $A \colon \Set_{\le d}(\mathcal{V}) \to \Set_{\le \kappa}(\mathcal{V})$ to represent a $d$-puc on the vertices of $\mathcal{V}$.
The function $\Delta$ indicates whether the room $\sigma$ exists for each $(d+1)$-set $\sigma$ of $\mathcal{V}$; $\Delta(\sigma) \neq 0$ implies that the room $\sigma$ exists.
For simplicity, we call a $(d+1)$-set $\sigma$ of $\mathcal{V}$ a room if $\Delta(\sigma) \neq 0$; and we call a facet of a room its wall.
For each wall $\sigma_{-i}$ of a room $\sigma$, the function $A$ returns at most $\kappa$ distinct vertices such that, for each $v$ in $A(\sigma_{-i})$, the set $\sigma_{-i} \cup \{ v \}$ is a room.
For simplicity, we write $\overline{A(\sigma_{-i})}$ for the set $A(\sigma_{-i}) \setminus \{ \sigma_{i} \}$ for each room $\sigma$ and for each $i \in \intrange{0}{d}$.

Unfortunately, we are unaware of a way of syntactically enforcing the functions $\Delta$ and $A$ to satisfy the above conditions when we formulate search problems in $\TFNP$.
We add the following violations to the solutions for our $\TFNP$ problems when we do:
\begin{itemize}
    \item a room $\sigma = \{ \sigma_{0}, \sigma_{1} \dots, \sigma_{d} \}$ such that $\sigma_{i}$ does not belong $A(\sigma_{-i})$ for some $i \in \intrange{0}{d}$;
    \item a room $\sigma = \{ \sigma_{0}, \sigma_{1} \dots, \sigma_{d} \}$ such that $\overline{A(\sigma_{-i})} = \emptyset$ for some $i \in \intrange{0}{d}$;
    \item a room $\sigma = \{ \sigma_{0}, \sigma_{1} \dots, \sigma_{d} \}$ such that, for some $i \in \intrange{0}{d}$, there is a vertex $v \in A(\sigma_{-i})$ such that $\Delta(\sigma_{-i} \cup \{ v \}) = 0$; and
    \item a room $\sigma = \{ \sigma_{0}, \sigma_{1} \dots, \sigma_{d} \}$ such that, for some pair of two distinct walls $\sigma_{-i}$ and $\sigma_{-j}$, $\left| \overline{A(\sigma_{-i})} \right| + \left| \overline{A(\sigma_{-j})} \right|$ is odd.
\end{itemize}

Let $E$ be a finite set, and let $k$ be a positive integer.
When we formulate a search problem in $\TFNP$, we consider a rank function to be a function $R: \Set_{\le 2k + 1}(E) \to \intrange{0}{2k + 1}$.
Naturally, we are unaware of a way of syntactically enforcing that the function $R$ is actually a rank function.
Hence, we add the following violations to solutions:
\begin{itemize}
    \item a $(2k + 1)$-subset $X$ of $E$ such that $R(X) > |X|$;
    \item a $2k$-subset $X$ of $E$ and an element $e \in E$ such that $R(X) > R(X \cup \{ e \})$ or $R(X \cup \{ e \}) > R(X) + 1$;
    \item a $(2k - 1)$-subset $X$ of $E$ and two elements $e_{0}, e_{1} \in E$ such that $R(X \cup \{ e_{0} \}) = R(X \cup \{ e_{1} \} = R(X)$, but $R(X \cup \{ e_{0}, e_{1} \}) \neq R(X)$; and
    \item an element $e$ in $E$ such that $R(\{ e \}) = 0$.
\end{itemize}

We are ready to define a $\TFNP$ problem based on \cref{Th:GeneralTheorem}, a problem of finding another independent simplex on a weak pseudo-manifold when we have a known independent simplex.

\begin{definition}
    Let $d \ge 1$ and $\kappa \ge 2$ be constant integers.
    The search problem $(d, \kappa)$-\AnotherIndependent ($(d, \kappa)$-\AIRPUC for short) is defined as follows:
    Given three Boolean circuits $\Delta: \Set_{\le d + 1}(\{ 0, 1 \}^{n}) \to \intrange{-1}{+1}$, $A: \Set_{\le d}(\{ 0, 1 \}^{n}) \to \Set_{\le \kappa}(\{ 0, 1 \}^{n})$, and $R: \Set_{\le 2d+1}(\{ 0, 1 \}^{n}) \to \intrange{0}{2d+1}$, and a set $\sigma^{*} := \{ \sigma^{*}_{0}, \sigma^{*}_{1}, \dots, \sigma^{*}_{d} \}$ such that $\Delta(\sigma^{*}) \neq 0$ and $R(\sigma^{*}) = d + 1$, find one of the following:
    \begin{enumerate}[label = (\arabic*)]
        \item a $(d + 1)$-set $\tau = \{ \tau_{0}, \tau_{1}, \dots \tau_{d} \}$ such that $\sigma^{*} \neq \tau$, $\Delta(\tau) \neq 0$, and $R(\tau) = d + 1$;
        \item a $(d + 1)$-set $x = \{ x_{0}, x_{1}, \dots, x_{d} \}$ such that $\Delta(x) \neq 0$ and, for some $i$, $x_{i}$ does not belong to $A(x_{-i})$;
        \item a $(d + 1)$-set $x = \{ x_{0}, x_{1}, \dots, x_{d} \}$ such that $\Delta(x) \neq 0$ and, for some facet $x_{-i}$, the set $\overline{A(x_{-i})}$ has either no element or an element $y$ such that $\Delta(x_{-i} \cup \{ y \}) = 0$;
        \item a $(d + 1)$-set $x = \{ x_{0}, x_{1}, \dots, x_{d} \}$ such that $\Delta(x) \neq 0$ and, for some pair of two facets $x_{-i}$ and $x_{-j}$, $\left| \overline{A(x_{-i})} \right| + \left| \overline{A(x_{-j})} \right|$ is odd;
        \item a set $X \in \Set_{\le 2d}(\{ 0, 1 \}^{n})$ such that $R(X) > |x|$;
        \item a set $X \in \Set_{\le 2d}(\{ 0, 1 \}^{n})$ and an element $e \in \{ 0, 1 \}^{n}$ such that either $R(X) > R(X \cup \{ e \})$ or $R(X \cup \{ e \}) > R(X) + 1$;
        \item a set $X \in \Set_{\le 2d-1}(\{ 0, 1 \}^{n})$ and two elements $e_{0}, e_{1} \in \{ 0, 1 \}^{n}$ such that $R(X \cup \{ e_{0} \}) = R(X \cup \{ e_{1} \}) = R(X)$, but $R(X \cup \{ e_{0}, e_{1} \}) \neq R(X)$; or
        \item an element $e$ in $\{ 0, 1 \}^{n}$ such that $R(\{ e \}) = 0$.
    \end{enumerate}
\end{definition}

When $\kappa = 2$, the functions $\Delta$ and $A$ implicitly define a $d$-weak pseudo-manifold. 
We call the problem $(d, 2)$-\AnotherIndependent the problem $d$-\problem{Another Independent Room on Weak Pseudo-Manifold} ($d$-\AIRPM for short).

We prove that $(d, \kappa)$-\AIRPUC is a $\PPA$-complete problem.
The membership of $\PPA$ is naturally follows from the proof of \cref{Th:GeneralTheorem}.
On the other hand, the $\PPA$-hardness of $(d, \kappa)$-\AIRPUC follows from a polynomial-time reduction from \Leaf.
Note that every $1$-weak pseudo-manifold is viewed as a two-regular graph.
The formal proof of \cref{MainResults01} can be found in \cref{Proof:MainResults01}.

\begin{theorem} \label{MainResults01}
    Let $d \ge 1$ and $\kappa \ge 2$ be positive integers.
    The problem $(d, \kappa)$-\AIRPUC is $\PPA$-complete.
\end{theorem}

We also consider a similar problem on a consistently orientable $d$-puc.
We call such a problem $d$-\AnotherIndependentwithOrientation ($d$-\AIRCOPUC for short); the formal definition of this problem can be found in \cref{Def:AISOPM}.

We add a violation related to the orientation of the $d$-puc to the solutions to the search problem.
We are also unaware of syntactically enforcing that a $d$-puc defined by the functions $\Delta$ and $A$ is consistently orientable.
Hence, we regard a pair of two distinct walls of a room whose orientation condition is inconsistent as a solution.
In other words, a room $\sigma$ that contains two distinct walls $\sigma_{-i}$ and $\sigma_{-j}$ such that $|s^{\neq}(\sigma, \sigma_{-i})| \neq |s^{\neq}(\sigma, \sigma_{-j})|$ is a solution to $d$-\AIRCOPUC.

\begin{definition} \label{Def:AISOPM}
    Let $d \ge 1$ and $\kappa \ge 2$ be constant integers.
    The problem $(d, \kappa)$-\AnotherIndependentwithOrientation ($(d, \kappa)$-\AIRCOPUC for short) is defined as follows:
    Given three Boolean circuits $\Delta: \Set_{\le d+1}(\{ 0, 1 \}^{n}) \to \intrange{-1}{+1}$, $A: \Set_{\le d}(\{ 0, 1 \}^{n}) \to \Set_{\le \kappa}(\{ 0, 1 \}^{n})$, and $R: \Set_{\le 2d+1}(\{ 0, 1 \}^{n}) \to \intrange{0}{2d+1}$, and a set $\sigma^{*} = \{ \sigma_{0}^{*}, \sigma_{1}^{*}, \dots, \sigma_{d}^{*} \}$ such that $\Delta(\sigma^{*}) \neq 0$, $R(\sigma^{*}) = d + 1$, and $|s^{\neq}(\sigma^{*}, \sigma_{-d}^{*})| > 0$,
    find one of the following:
    \begin{enumerate}[label = (\arabic*)]
        \item a $(d+1)$-set $\tau = \{ \tau_{0}, \tau_{1}, \dots \tau_{d} \}$ such that $\sigma^{*} \neq \tau$, $\Delta(\tau) \neq 0$, and $R(\tau) = d + 1$;
        \item a $(d+1)$-set $x = \{ x_{0}, x_{1}, \dots, x_{d} \}$ such that $\Delta(x) \neq 0$ and, for some $i$, the vertex $x_{i}$ does not belong to $A(x_{-i})$;
        \item a $(d+1)$-set $x = \{ x_{0}, x_{1}, \dots, x_{d} \}$ such that $\Delta(x) \neq 0$ and, for some facet $x_{-i}$, the set $\overline{A(x_{-i})}$ has either no element or an element $y$ such that $\Delta(x_{-i} \cup \{ y \}) = 0$;
        \item a $(d+1)$-set $x = \{ x_{0}, x_{1}, \dots, x_{d} \}$ such that $\Delta(x) \neq 0$ and, for some pair of two facets $x_{-i}$ and $x_{-j}$, $\left| \overline{A(x_{-i})} \right| + \left| \overline{A(x_{-j})} \right|$ is odd;
        \item a $(2d+1)$-subset $X \in \Set_{\le 2d+1}(\{ 0, 1 \}^{n})$ such that $R(X) > |x|$;
        \item a $2d$-subset $X \in \Set_{\le 2d}(\{ 0, 1 \}^{n})$ and an element $e \in \{ 0, 1 \}^{n}$ such that either $R(X) > R(X \cup \{ e \})$ or $R(X \cup \{ e \}) > R(X) + 1$;
        \item a $(2d-1)$-subset $X \in \Set_{\le 2d-1}(\{ 0, 1 \}^{n})$ and two elements $e_{0}, e_{1} \in \{ 0, 1 \}^{n}$ such that $R(X \cup \{ e_{0} \}) = R(X \cup \{ e_{1} \}) = R(X)$, but $R(X \cup \{ e_{0}, e_{1} \}) \neq R(X)$;
        \item an element $e$ in $\{ 0, 1 \}^{n}$ such that $R(\{ e \}) = 0$; or
        \item a set $\sigma = \{ \sigma_{0}, \sigma_{1}, \dots, \sigma_{d} \}$ such that $\Delta(\sigma) \neq 0$ and $|s^{\neq}(\sigma, \sigma_{-i})| \neq |s^{\neq}(\sigma, \sigma_{-j})|$ for some pair of two facets $\sigma_{-i}$ and $\sigma_{-j}$ of $\sigma$.
    \end{enumerate}
    Here, for each set $\sigma = \{ \sigma_{0}, \sigma_{1}, \dots, \sigma_{d} \}$, and for each facet $\sigma_{-i}$ of $\sigma$, we define
    \[ s^{\neq}(\sigma, \sigma_{-i}) := \left\{ \tau = \sigma_{-i} \cup \{ v \} : v \in \overline{A(\sigma_{-i})} \text{ and } \Delta( \tau) \cdot (-1)^{\mathrm{pos}_{\prec_{lex}}^{\tau}(v)} \neq \Delta(\sigma) \cdot (-1)^{\mathrm{pos}_{\prec_{lex}}^{\sigma}(\sigma_{i})} \right\}. \]
\end{definition}

When $\kappa = 2$, we can interpret the topological space specified by the functions $\Delta$ and $A$ as an orientable $d$-weak pseudo-manifold.
We call the problem $(d, 2)$-\AnotherIndependentwithOrientation the problem $d$-\problem{Another Independent Room on Orientable Weak Pseudo-Manifold} ($d$-\AIRCOPM for short).

We prove that $d$-\AIRCOPUC is a $\PPAD$-complete problem.
The $\PPAD$-hardness of this problem follows from the same approach to show the $\PPA$-hardness of the problem $(d, \kappa)$-\AIRPUC.
To prove the membership of the class $\PPAD$, we need to observe the orientation on a graph obtained by the proof of the membership of $\PPA$ for the problem $(d, \kappa)$-\AIRPUC.
The formal proof of \cref{MainResults02} can be found in \cref{Proof:MainResults02}.

\begin{theorem} \label{MainResults02}
    Let $d \ge 1$ and $\kappa \ge 2$ be constant integers.
    The problem $d$-\AIRCOPUC is $\PPAD$-complete.
\end{theorem}

\section{Proofs of Main Results} \label{Sec:Proofs}
\subsection{Basic Properties of Local Rank Functions} \label{Sec:Properties-LocalRankFunction}
In this section, we prove several properties for a local rank function.

Let $E$ be a finite set; and let $k$ be a non-negative integer.
Throughout this section, we consider a $k$-local rank function $r: E \to \mathbb{Z}_{\ge 0}$.
For a subset $X \subseteq E$, we define the closure $\cl_{r}(X)$ of $X$ as the set of elements $e \in E$ such that $r(X \cup \{ e \}) = r(X)$, i.e., $\cl_{r}(X) := \{ e \in E : r(X \cup \{ e \}) = r(X) \}$.

\begin{proposition} \label{Prop:Generalization-2ndCondition}
    For all subsets $X \subseteq Y \subseteq E$ with $|Y| \le 2k+1$, it satisfies that $r(X) \le r(Y)$.
\end{proposition}
\begin{proof}
    Prove by induction on the number of elements in $Y \setminus X$.
    If $|Y \setminus X| = 1$, it immediately follows from the second condition of the $k$-local rank function.

    In the inductive step, we suppose that the statement holds when $|Y \setminus X| = m$ for any positive integer $m$.
    Now, we show that $r(X) \le r(Y)$ when $|Y \setminus X| = m+1$.
    Fix some element $y \in Y \setminus X$, and we consider the set $Y' = Y \setminus \{ y \}$.
    From the inductive hypothesis, it holds that $r(X) \le r(X \cup Y')$ since $|Y' \setminus X| = m$.
    Combining this fact and the second condition of the $k$-local rank function, we obtain that $r(X) \le r(X \cup Y') \le r(X \cup Y' \cup \{ y \}) = r(X \cup Y)$.
\end{proof}

\begin{proposition} \label{Prop:Genralization-3rdCondition}
    For all subsets $x = \{ x_{1}, x_{2}, \dots, x_{n} \}$ and $y = \{ y_{1}, y_{2}, \dots y_{m} \}$ with $n + m \le 2k+1$, it holds that $r(x \cup \{ y_{1} \}) = r(x \cup \{ y_{2} \}) = \cdots = r(x \cup \{ y_{m} \}) = r(x) \implies r(x \cup y) = r(x)$.
\end{proposition}
\begin{proof}
    Prove by induction on the number of elements in $Y$.
    When $|Y| = 1$, the statement is trivial; and when $|Y| = 2$, the statement naturally follows from the definition of the $k$-local function.

    In the inductive step, we suppose that the statement follows when $|Y| = m$ for any positive integer $m$.
    Now, we show that the statement also holds when $|Y| = m + 1$.
    Let $Y := \{ y_{1}, y_{2}, \dots, y_{m+1} \}$, $Y' := Y \setminus \{ y_{m+1} \}$, and $Z := X \cup \{ y_{m+1} \}$.
    From the third condition of the rank function, for every element in $y' \in Y'$, it holds that $r(X \cup \{ y_{m+1}, y' \}) = r(X)$ since $r(X \cup \{ y_{m+1} \}) = r(X \cup \{ y' \}) = r(X)$.
    Combining $r(Z \cup \{ y_{1} \}) = r(Z \cup \{ y_{2} \}) = \cdots = r(Z \cup \{ y_{m} \})$ with the inductive hypothesis, we obtain that $r(X \cup Y) = r(Z \cup Y') = r(Z) = r(X)$.
\end{proof}

\begin{corollary} \label{Cor:ClosurePreservation}
    Consider any subset $X \subseteq E$ with $|X| \le k$.
    For each subset $Y \subseteq \cl_{r}(X)$ satisfying that $|Y| \le k$ and $r(X) = r(Y)$, it holds that $r(X) = r(X \cup Y) = r(Y)$.
\end{corollary}
\begin{proof}
    By definition, every element $y$ in $\cl_{r}(X)$ satisfies that $r(X \cup \{ y \}) = r(X)$.
    Hence, the statement follows from \cref{Prop:Genralization-3rdCondition}.
\end{proof}

\begin{proposition} \label{Prop:ClosureHierarchy}
    Consider any independent set $x = \{ x_{0}, x_{1}, \dots, x_{d} \}$ with respect to $r$.
    For each $i \in \intrange{0}{d-1}$, if the element $e$ does not belong to $\cl_{r}(x_{< i+1})$, then $e$ also does not belong to $\cl_{r}(x_{< i})$, where $x_{< i} := \{ x_{0}, x_{1}, \dots, x_{i-1} \}$ for every $i \in \intrange{0}{d-1}$.
\end{proposition}
\begin{proof}
    For the sake of contradiction, we assume that there exists an element $e$ in $E$ such that $r(x_{< i+1} \cup \{ e \}) = r(x_{< i+1}) + 1$ and $r(x_{< i} \cup \{ e \}) = r(x_{< i})$ for some $i \in \intrange{0}{d-1}$.
    Let $X := x_{< i} \cup \{ e \}$.
    Hence, we obtain that \[ i = r(x_{< i}) = r(x_{< i} \cup \{ e \}) \le r(x_{< i} \cup \{ e \} \cup \{ x_{i} \})) = r(x_{i+1} \cup \{ e \}) = r(x_{< i+1}) + 1 = i + 2, \]
    which contradicts from the second condition for the $k$-local rank function.
\end{proof}

\begin{corollary} \label{Cor:RankEquivalence}
    For every independent set $x = \{ x_{0}, x_{1}, \dots, x_{k} \}$ with respect to $r$, if we take a set $y = \{ y_{0}, y_{1}, \dots, y_{k-1} \}$ as $y_{i} \in \cl_{r}(x_{< i+1}) \setminus \cl_{r}(x_{< i})$ for each $i \in \intrange{0}{k-1}$, then it satisfies that $r(y_{< i}) = r(x_{< i})$ for each $i \in \intrange{0}{d-1}$, where $x_{< i} := \{ x_{0}, x_{1}, \dots, x_{i-1} \}$ and $y_{< i} := \{ y_{0}, y_{1}, \dots, y_{i-1} \}$ for every $i \in \intrange{0}{k-1}$.
\end{corollary}
\begin{proof}
    Prove by induction on the index $i \in \intrange{0}{d-1}$.
    When $i = 0$, the statement is trivial since $x_{< 0} = \emptyset = y_{< 0}$.

    In the inductive step, we suppose that $r(y_{< i}) = r(x_{< i})$ for any integer $i \in \intrange{0}{d-2}$.
    Now, we show that $r(y_{< i+1}) = r(x_{< i+1})$.
    Combining \cref{Prop:ClosureHierarchy} with $y_{< i} \subseteq \cl_{r}(x_{< i})$, we obtain that $r(x_{< i} \cup y_{< i}) = r(x_{< i})$.
    It holds that $r(y_{< i}) \le r(y_{< i} \cup \{ x_{i} \}) \le r(y_{< i} \cup x_{< i}) = r(x_{< i}) = r(y_{< i})$ from the inductive hypothesis and the monotonicity (i.e., \cref{Prop:Generalization-2ndCondition}).
    If $r(y_{< i} \cup \{ y_{i} \}) = r(y_{i})$, then it follows that $r(y_{< i} \cup x_{< i} \cup \{ y_{i} \}) = r(y_{< i}) = r(x_{< i})$ from \cref{Prop:ClosureHierarchy}.
    This contradicts $y_{i} \notin \cl_{r}(x_{< i})$ (i.e., $r(x_{< i} \cup \{ y_{i} \}) = r(x_{< i}) + 1$).
\end{proof}

\subsection{Generalization of Lova\'{a}sz's theorem} \label{Sec:GeneralizationLovaszTheorem} 
In this section, we prove \cref{Th:GeneralTheorem}, a generalization of Lov\'{a}sz's theorem.

Let $d$ be positive integer; and let $\mathcal{C} = (V, \Sigma)$ be a $d$-puc.
Consider a $k$-local rank function $r: 2^{V} \to \mathbb{Z}_{\ge 0}$ satisfying that $r(X) > 0$ for every non-empty subset $X$ of $V$.
Assume that we have an independent room $\sigma^{*} = \{ \sigma_{0}^{*}, \sigma_{1}^{*}, \dots, \sigma_{d}^{*} \}$ with respect to $r$ (i.e., $r(\sigma^{*}) = d + 1$) such that the number of other rooms that have $\sigma_{-d}^{*}$ as a wall is odd.

Let $Q$ denote the family of $d$-sets of $V$ whose elements can be ordered as $x_{0}, x_{1}, \dots, x_{d-1}$ so that $x_{i} \in \cl_{r}(\sigma_{< i+1}^{*}) \setminus \cl_{r}(\sigma_{< i}^{*})$ for each $i \in \intrange{0}{d-1}$.
We say that a room $\tau$ is active if it has at least one wall in $Q$.

Let $\tau = \{ \tau_{0}, \tau_{1}, \dots, \tau_{d} \}$ be any active room.
We prove the following two properties:
\begin{enumerate}[label = (\Roman*)]
    \item If $\tau$ is independent (i.e., $r(\tau) = d + 1$), then $\tau$ has exactly one wall that belongs to $Q$; \label{1stProperty}
    \item otherwise, $\tau$ has exactly two walls that belong to $Q$. \label{2ndProperty}
\end{enumerate}
For each pair of two walls $\tau_{-i_{0}}$ and $\tau_{-i_{1}}$ of any room $\tau$ in $\Sigma$, the total number of other rooms in $\Sigma$ that share $\tau_{i_{0}}$ or $\tau_{i_{1}}$ with $\tau$ is positive even.
Recall that the known independent room $\sigma$ has the odd number of other rooms in $\Sigma$ that share the wall $\sigma_{-d}$ with $\sigma$.
Combining two facts \ref{1stProperty} and \ref{2ndProperty} with the handshaking lemma, we obtain the existence of another independent room in $\Sigma$ with respect to $r$.

We first prove the property \ref{1stProperty}.
Suppose that the active room $\tau$ is independent with respect to $r$. Without loss of generality, we can assume that the wall $\tau_{-d}$ belongs to the set $Q$.
We now show that the vertex $\tau_{d}$ does not belong to $\cl_{r}(\sigma_{< d}^{*})$.
For the sake of contradiction, we assume that $\tau_{d}$ is in $\cl_{r}(\sigma_{< d}^{*})$.
From \cref{Cor:RankEquivalence} and \cref{Cor:ClosurePreservation}, it satisfies that $r(\tau_{< d}) = r(\tau_{< d} \cup \sigma_{< d}^{*}) = r(\sigma_{< d}^{*}) = d$.
Since, for every $j < d$, the vertex $\tau_{j}$ belongs to $\cl_{r}(\sigma_{< d}^{*})$, it holds that $r(\sigma_{< d}^{*} \cup \tau_{< d} \cup \{ \tau_{d} \}) = r(\sigma_{< d}^{*})$ from \cref{Prop:Genralization-3rdCondition} and our assumption.
Combining these facts with \cref{Prop:Generalization-2ndCondition}, we obtain that $d + 1 = r(\tau_{< d} \cup \{ \tau_{d} \} ) \le r(\sigma_{< d}^{*} \cup \tau_{< d} \cup \{ \tau_{d} \}) = d$, which is a contradiction.
Therefore, the active room that is also independent with respect to $r$ has exactly one wall that belongs to $Q$.

Next, we show that the active room $\tau$ has exactly two walls in $Q$ when $r(\tau) < d + 1$.
Without loss of generality, we can assume that the wall $\tau_{-d}$ belongs to the set $Q$.
It follows that $r(\tau) = r(\tau_{< d}) = r(\sigma_{< d}^{*}) = d$ and $\tau_{d} \in \cl_{r}(\sigma_{< d}^{*})$ from \cref{Prop:Genralization-3rdCondition} and \cref{Cor:ClosurePreservation}.
By \cref{Prop:ClosureHierarchy}, there exists a unique $i$ such that $\tau_{d} \in \cl_{r}(\sigma_{< i+1}^{*}) \setminus \cl_{r}(\sigma_{< i}^{*})$.
Hence, the facet $x_{-i}$ also belongs to the set $Q$.
The active room that is not independent with respect to $r$ has exactly two walls that belongs to $Q$.

\subsection{$\PPA$-completeness of \AIRPUC} \label{Proof:MainResults01}
This section proves \cref{MainResults01}.
We first prove that the problem $(d, \kappa)$-\AIRPUC belongs to the class $\PPA$.
To prove this, we construct a polynomial-time reduction from $(d, \kappa)$-\AIRPUC to \Odd (see \cref{Def:Odd}), a $\PPA$-complete problem.
The proof of \cref{Lemma:PPA-Memnbership} can be found in \cref{Proof:PPA-Membership}.

\begin{definition} \label{Def:Odd}
    Let $d \ge 2$ be a constant integer.
    The problem \Odd is defined as follows:
    Given a Boolean circuit $N \colon \{ 0, 1 \}^{n} \to \Set_{\le d}(\{ 0, 1 \}^{n})$ and a node $v^{*}$ in $\{ 0, 1 \}^{n}$ such that $|N(v^{*})|$ is odd, find one of the following:
    \begin{enumerate}[label = (\arabic*)]
        \item a node $v$ in $\{ 0, 1 \}^{n}$ such that $v \neq v^{*}$, and $|N(v)|$ is odd;
        \item a pair of two nodes $u$ and $v$ in $\{ 0, 1 \}^{n}$ such that $u \in N(v)$ and $v \notin N(u)$.
    \end{enumerate}
\end{definition}

\begin{theorem}[\citeauthor{Pap94} \cite{Pap94}] \label{Th:Odd-PPA}
    The problem \Odd is $\PPA$-complete.
\end{theorem}

\begin{lemma} \label{Lemma:PPA-Memnbership}
    Let $d \ge 1$ and $\kappa \ge 2$ be constant integers.
    There is a polynomial-time reduction from $(d, \kappa)$-\AIRPUC to \Odd.
\end{lemma}

Let us move on to proving the $\PPA$-hardness of $(d, \kappa)$-\AIRPUC.
Our proof consists of the following two steps:
First, we show a polynomial-time reduction from $(d, \kappa)$-\AIRPUC to $(d+1, \kappa)$-\AIRPUC for each constant $d \ge 1$;
and second, we prove that $(d, \kappa)$-\AIRPUC is $\PPA$-hard even if $d = 1$ and $\kappa = 2$.
In order to prove the second part, we show a polynomial-time reduction from \Leaf to $1$-\AIRPM.

\begin{lemma} \label{Lemma:IncreaseDimension}
    Let $d \ge 1$ and $\kappa \ge 2$ be constant integers.
    There is a polynomial-time reduction from $(d, \kappa)$-\AIRPUC to $(d + 1, \kappa)$-\AIRPUC.
\end{lemma}
\begin{proof}
    Let $\mathcal{V}$ be a set of vertices of the original instance; and let $\mathcal{I} := \langle \Delta: \Set_{\le d + 1}(\mathcal{V}) \to \intrange{-1}{+1}, A: \Set_{\le d}(\mathcal{V}) \to \Set_{\le \kappa}(\mathcal{V}), \sigma^{*} \rangle$ be an instance of $(d, \kappa)$-\AIRPUC.
    We now construct an instance of $(d+1, \kappa)$-\AIRPUC.

    We add three additional vertices $v_{0, 0}$, $v_{0, 1}$, and $v_{1, 0}$ to $\mathcal{V}$; we denote by $\mathcal{V}'$ the set of vertices of the reduced instance.
    We first define the function $\Delta' : \Set_{\le d + 2}(\mathcal{V}') \to \intrange{-1}{+1}$ as follows: For each subset $X \subseteq \mathcal{V}'$ with $|X| \le d + 2$, $\Delta'(X) := (-1)^{i} \cdot \Delta(X \cap \mathcal{V})$ if $|X \cap \mathcal{V} | = d + 1$ and some additional vertex $v_{b, c}$ belongs to $X$; otherwise, $\Delta'(X) := 0$.
    Next, we define the function $A': \Set_{\le d}(\mathcal{V}') \to \Set_{\le \kappa}(\mathcal{V}')$ as follows: 
    For each $X \subseteq \mathcal{V}'$ with $|X| \le d+1$,
    \begin{align*}
        A'(X) := \begin{cases}
          A(X \cap \mathcal{V}) & \text{ if } | X \cap \mathcal{V} | = d \text{ and } | X \setminus \mathcal{V} | = 1; \\
          \{ v_{0, 0}, v_{0, 1}, v_{1, 0} \} & \text{ if } |X \setminus \mathcal{V}| = 0$, $\Delta(X) \neq 0, \text{ and $|A(X \setminus \{ x \})|$ is odd for every $x \in X$}; \\
          \{ v_{0, 0}, v_{1, 0} \} & \text{ if } |X \setminus \mathcal{V} | = 0$, $\Delta(X) \neq 0, \text{ and $|A(X \setminus \{ x \})|$ is not odd for some $x \in X$}; \\
          \emptyset & \text{ otherwise.}
        \end{cases}
    \end{align*}
    Finally, we define the function $R': \Set_{\le 2d + 3}(\mathcal{V}') \to \intrange{0}{2d+3}$ as follows:
    For each $X \subseteq \mathcal{V}'$, 
    \begin{align*}
        R'(X) := \begin{cases}
            R(X \cap \mathcal{V}) + 1 & \text{ if } v_{1, 0} \in X; \\
            |X \setminus \mathcal{V}| & \text{ if } v_{1, 0} \notin X \text{ and } X \cap \mathcal{V} = \emptyset; \\
            R(X \cap \mathcal{V}) & \text{otherwise.}
        \end{cases}
    \end{align*}
    
    We set $\hat{\sigma}^{*}$ as $\sigma^{*} \cup \{ v_{1, 0} \}$.
    Since $\sigma^{*}$ satisfies that $\Delta(\sigma^{*}) \neq 0$ and $R(\sigma^{*}) = d + 1$, $\hat{\sigma}^{*}$ satisfies that $\Delta(\hat{\sigma}^{*}) \neq 0$ and $R'(\hat{\sigma}^{*}) = R(\sigma^{*}) + 1 = d + 2$.
    Hence, the $(d+1)$-simplex $\hat{\sigma}^{*}$ is independent with respect to $R'$.

    We complete constructing the reduced $(d+1, \kappa)$-\AIRPUC instance $\mathcal{I}' := \langle \Delta'; A'; R'; \hat{\sigma}^{*} \rangle$.
    It is not hard to see that our reduction can be computed in polynomial time.
    What remains is to prove that we can efficiently obtain a solution to the original $(d, \kappa)$-\AIRPUC instance from every solution to the reduced $(d+1, \kappa)$-\AIRPUC instance.

    Consider the case where we obtain a $(d+2)$-set $x = \{ x_{0}, x_{1}, \dots, x_{d+1} \}$ such that $\Delta'(x) \neq 0$ and $R'(x) = d+2$.
    If the vertex $v_{1, 0}$ is in $x$, the set $x \cap \mathcal{V}$ is a solution to the original instance since $R(x \cap \mathcal{V}) = d + 1$.
    Otherwise (i.e., if $v_{1, 0}$ is not in $x$), we obtain a solution to the original instance since $R(x \cap \mathcal{V}) > |x \cap \mathcal{V}| = d + 1$.

    Consider the case where we obtain a $(d+2)$-set $x = \{ x_{0}, x_{1}, \dots, x_{d+1} \}$ such that $\Delta'(x) \neq 0$, and some vertex $x_{i}$ in $x$ does not belong to $A'(x_{-i})$.
    By the definition of $\Delta'$, the set $x$ contains exactly one of the vertices in $\{ v_{0, 0}, v_{0, 1}, v_{1, 0} \}$; without loss of generality, we assume that $x_{0} = v_{b, c}$.
    By the definition of $A'$, $x_{0}$ belongs to $A'(x_{-0})$.
    Hence, there is an integer $i \in \intrange{1}{d+1}$ such that $x_{i}$ does not belong to $A'(x_{-i})$.
    Again, by the definition of $A'$, $A'(x_{-i}) = A(x_{-i} \cap \mathcal{V})$.
    This implies that $x_{-i} \cap \mathcal{V}$ is a solution to the original instance.

    Consider the case where we obtain a $(d+2)$-set $x = \{ x_{0}, x_{1}, \dots, x_{d+1} \}$ such that $\Delta'(x) \neq 0$ and, for some facet $x_{-i}$, the set $A(x_{-i})$ has either no element or an element $y$ such that $\Delta'(x_{-i} \cup \{ y \}) = 0$.
    By the definition of $\Delta'$, the set $x$ contains one of the vertices in $\{ v_{0, 0}, v_{0, 1}, v_{1, 0} \}$; without loss of generality, we assume that $x_{0} = v_{b, c}$.
    By the definition of $A'$, for each $i \in \intrange{1}{d+1}$, it satisfies that $A'(x_{-i}) \cap \mathcal{V} = A(x \setminus \{ x_{i}, x_{d+1} \})$.
    Thus, $x_{-0}$ is a solution to the original instance when $A'(x_{-i})$ has either no vertex or a vertex $y$ such that $\Delta'(x_{-i} \cup \{ y \}) = 0$.
    Finally, we observe that $A'(x_{-0})$ contains a vertex $y$ such that $\Delta'(x_{-0} \cup \{ y \}) = 0$.
    Since $\Delta'(x) \neq 0$, we know that $\Delta(x_{-0}) \neq 0$.
    Therefore, each vertex $y$ in $A'(x_{-0})$ is one of the vertices $\{ v_{0, 0}, v_{0, 1}, v_{1, 0} \}$. 
    This implies that $\Delta'(x_{-0} \cup \{ y \}) = 0$.
    From the above observation, we can efficiently obtain a solution to the original instance from any set $x = \{ x_{0}, x_{1}, \dots, x_{d+1} \}$ such that $\Delta'(x) \neq 0$ and, for some facet $x_{-i}$, the set $A(x_{-i})$ has either no vertex or a vertex $y$ such that $\Delta'(x_{-i} \cup \{ y \}) \neq 0$.

    Consider the case where we obtain a $(d+2)$-set $x = \{ x_{0}, x_{1}, \dots, x_{d+1} \}$ such that $\Delta'(x) \neq 0$, and $\left| \overline{A'(x_{-i})} \right| + \left| \overline{A'(x_{-j})} \right|$ is odd for some pair of two walls $x_{-i}$ and $x_{-j}$.
    By definition, we can assume that $x_{0}$ is in $\{ v_{0, 0}, v_{0, 1}, v_{1, 0} \}$ and $x_{i}$ is in $\mathcal{V}$ for every $i > 0$ without loss of generality. Thus, $\Delta(x_{-0}) \neq 0$.
    We suppose that for every wall $x_{-i}$ of $x$, the set $A'(x_{-i})$ contains at least two vertices (one of them is the vertex $x_{i}$) and does not have a vertex $y$ such that $\Delta'(x_{-i} \cup \{ y \}) = 0$; otherwise, we can efficiently obtain a solution to the original instance by the previous paragraphs.
    For the sake of contradiction, we assume that for each pair of two walls $f^{i}$ and $f^{j}$ of $x_{-0}$, it holds that $| A(f^{i}) \setminus \{ x_{i} \} | + | A(f^{j}) \setminus \{ x_{j} \} |$ is positive even, where $f^{i} := x_{-0} \setminus \{ x_{i} \}$, $f^{j} := x_{-0} \setminus \{ x_{j} \}$, and $i, j \in \intrange{1}{d+1}$.
    Then, there is a wall $x_{-i}$ such that $i > 0$ and $\left| \overline{A'(x_{-0})} \right| + \left| \overline{A'(x_{-i})} \right|$ is odd.
    Furthermore, exactly one of the following statements holds:
    \begin{enumerate*}[label = (\roman*)]
        \item for every facet $f^{i}$ of $x_{-0}$, $|A(f^{i}) \setminus \{ x_{i} \}|$ is odd; or
        \item for every facet $f^{i}$ of $x_{-0}$, $|A(f^{i}) \setminus \{ x_{i} \}|$ is positive even.
    \end{enumerate*}
    In the former case, $\left| \overline{A'(x_{-0})} \right|$ is positive even; and otherwise, $\left| \overline{A'(x_{-0})} \right|$ is odd.
    Therefore, $\left| \overline{A'(x_{-0})} \right| + \left| \overline{A'(x_{-i})} \right|$ is positive even, which is a contradiction.

    Consider the case where we obtain a subset $x$ such that $R'(x) > |x|$.
    By the definition of $R'$, there are two cases where $v_{1, 0}$ is in $x$ or not.
    If $v_{1, 0}$ is in $x$, then it satisfies that $|x| \ge |x \cap \mathcal{V}| + 1$ and $R'(x) = R(x \cap \mathcal{V}) + 1$.
    Hence, it holds that \[ | x \cap \mathcal{V} | + 1 \le |x| < R'(x) = R(x \cap \mathcal{V}) + 1, \]
    which implies that $R(x \cap \mathcal{V}) > | x \cap \mathcal{V}|$.
    The set $x \cap \mathcal{V}$ is a solution to the original instance.
    Next, we consider the case where $v_{1, 0}$ does not belong to $x$.
    Combining $R'(x) > |x|$ with the definition of $R'$, we know that $x \cap \mathcal{V} \neq \emptyset$.
    Therefore, we obtain that \[ |x \cap \mathcal{V}| \le |x| < R'(x) = R(x \cap \mathcal{V}),\] which implies that the set $x \cap \mathcal{V}$ is a solution to the original instance.

    Consider the case where we obtain a subset $x$ and an element $e$ such that either $R'(x) > R'(x \cup \{ e \})$ or $R'(x \cup \{ e \}) > R'(x) + 1$.
    We observe that $e \neq v_{1, 0}$. For the sake of contradiction, we suppose that $e = v_{1}$. In this case, it satisfies that either $R'(x \cup \{ e \}) = R'(x) + 1$ or $R'(x \cup \{ e \}) = R'(x)$, which is a contradiction.
    There are two cases where $v_{1, 0} \in X$ or not.
    Consider the case where $v_{1, 0} \in x$. It holds that $R'(x) = R(x \cap \mathcal{V}) + 1$ and $R'(x \cup \{ e \}) = R((x \cup \{ e \}) \cap \mathcal{V}) + 1$, which implies that we obtain $e \in \mathcal{V}$. Therefore, the set $x = x \cap \mathcal{V}$ and the element $e$ form a solution to the original instance.
    On the other hand (i.e., the element $v_{1}$ does not belong to $x$), it holds that $R'(x) = R(x \cap \mathcal{V})$ and $R'(x \cup \{ e \}) = R((x \cup e) \cap \mathcal{V})$, which also implies that $e \in \mathcal{V}$.
    Hence, the pair of the set $x \cap \mathcal{V}$ and the element $e$ is a solution to the original instance.

    Consider the case where we obtain a subset $x$ and two elements $e_{0}$ and $e_{1}$ such that $R'(x \cup \{ e_{0} \}) = R'(x \cup \{ e_{1} \}) = R'(x)$ and $R'(x \cup \{ e_{0}, e_{1} \}) \neq R'(x)$.
    By the definition of $R'$, we know that $e_{0} \neq v_{1} \neq e_{1}$ and $x \cap \mathcal{V} \neq \emptyset$.
    Since $R'(x \cup \{ e_{0}, e_{1} \}) \neq R'(x)$, we obtain that both elements $e_{0}$ and $e_{1}$ are in $\mathcal{V}$.
    Thus, $R'(x \cup \{ e_{0} \}) = R'(x \cup \{ e_{1} \}) = R'(x)$ implies that $R((x \cap \mathcal{V}) \cup \{ e_{0} \}) = R((x \cap \mathcal{V}) \cup \{ e_{1} \}) = R(x \cap \mathcal{V})$, and $R'(x \cup \{ e_{0}, e_{1} \}) \neq R'(x)$ implies that $R((x \cap \mathcal{V}) \cup \{ e_{0}, e_{1} \}) = R(x \cap \mathcal{V})$.
    The set $x \cap \mathcal{V}$ and two elements $e_{0}$ and $e_{1}$ form a solution to the original instance.

    Finally, we consider the case where we obtain an element $e$ such that $R'( \{ e \}) = 0$.
    By the definition of $R'$, we know that the element $e$ belongs to the set $\mathcal{V}$.
    Therefore, the element $e$ is also a solution to the original instance since $R'(\{ e \}) = R(\{ e \})$.
\end{proof}

Next, we prove the $\PPA$-hardness of $(1, \kappa)$-\AIRPUC. Precisely, we show the $\PPA$-hardness of $1$-\AIRPM. Note that every instance of $1$-\AIRPM is also an instance of $(1, \kappa)$-\AIRPUC.

We can regard a $1$-weak pseudo-manifold as a $2$-regular graph.
Our idea of the reduction is simple.
Recall that \Leaf is the problem of finding a node of degree one other than the given one in a graph of degree at most two.
We create a copy of the given graph, and we connect each node of degree one to its copy.
Consequently, we obtain a $2$-regular graph.

In \cref{Lemma:PPA-hardness}, we show that the problem $1$-\AIRPM is $\PPA$-hard even if a partition matroid is defined on the vertices of the $1$-weak pseudo manifold.
A matroid $(E, \mathcal{F})$ is called a \textit{partition matroid} if there is a partition $ E:= E_{1} \cup E_{2} \cup \cdots \cup E_{m}$ such that all blocks $E_{1}, E_{2}, \dots, E_{m}$ are pairwise distinct, and the family of independent set $\mathcal{F}$ is defined as follows: \[ \mathcal{F} := \{ I \subseteq E : \text{ for each $i \in \intrange{1}{m}$, } |I \cap E_{i}| \le 1 \}. \]
Hence, the rank function $r: 2^{E} \to \mathbb{Z}_{\ge 0}$ of a parttion matroid $(E, \mathcal{F})$ is specified as follows: For every subset $X \subseteq E$, \[ r(X) := \sum_{i = 1}^{m}{\min \left\{ 1, |X \cap E_{i}| \right\}}. \]
We can easily partition all vertices of the $1$-weak pseudo-manifold into two groups: One is the set of original vertices; and the other is the set of copies.
Thus, we obtain a partition matroid. Naturally, every independent $1$-simplex consists of the original and copy vertices.

\begin{lemma} \label{Lemma:PPA-hardness}
    There exists a polynomial-time reduction from \Leaf to $1$-\AIRPM.
\end{lemma}
\begin{proof}
    In order to simplify our proof shown below, we observe the next proposition.
    In other words, we can assume that there is no second type of solutions to any instance of \Leaf, without loss of generality.
    The proof of the next proposition can be found in \cref{Proof:BasicPropertyPPA}.

    \begin{proposition} \label{Prop:BasicPropetyPPA}
        Every instance $\mathcal{I} := \langle N: \{ 0, 1 \}^{n} \to \Set_{\le 2}(\{ 0, 1 \}^{n}); v^{*} \rangle$ of \Leaf can be reduced, in polynomial time, to another \Leaf instance $\mathcal{I}' := \langle N': \{ 0, 1 \}^{n} \to \Set_{\le 2}(\{ 0, 1 \}^{n}); v^{*} \rangle$ that satisfies the following conditions:
        \begin{enumerate*}[label = (\roman*)]
            \item Each node $v$ in $\{ 0, 1 \}^{n}$ does not belong to its neighborhood $N(v)$; and
            \item there is no second-type solution (i.e., for each pair of two distinct nodes $u$ and $v$ in $\{ 0, 1 \}^{n}$, $u \in N(v)$ if and only if $v \in N(u)$).
        \end{enumerate*}
    \end{proposition}

    Let $\langle N: \{ 0, 1 \}^{n} \to \Set_{\le 2}(\{ 0, 1 \}^{n}); v^{*} \rangle$ be an instance of \Leaf.
    From \cref{Prop:BasicPropetyPPA}, we can assume that, for each pair of nodes $x$ and $y$ in $\{ 0, 1 \}^{n}$, $y \in N(x)$ implies that $x \in N(y)$, without loss of generality.
    We now construct the $1$-\AIRPUC instance $\langle \Delta : \Set_{\le 2}(\mathcal{V}) \to \intrange{-1}{+1}; A: \mathcal{V} \to \Set_{\le 2}(\mathcal{V}); R: \Set_{\le 3}(\mathcal{V}) \to \intrange{0}{3}; \sigma^{*} \rangle$, where $\mathcal{V} := \{ 0, 1 \} \times \{ 0, 1 \}^{n}$.

    We first define the function $\Delta: \Set_{\le 2}(\mathcal{V}) \to \intrange{-1}{1}$ as follows:
    For each $\{ (b_{0}, v_{0}), (b_{1}, v_{1}) \} \in \Set_{\le 2}(\mathcal{V})$, $\Delta \left( \{ (b_{0}, v_{0}), (b_{1}, v_{1}) \} \right) = 1$ if one of the following conditions holds:
    \begin{enumerate}
        \item $b_{0} \neq b_{1}$, $v_{0} = v_{1}$, and $|N(v_{0})| = 1$, or  
        \item $b_{0} = b_{1}$, $v_{0} \neq v_{1}$, $v_{0} \in N(v_{1})$ and $v_{1} \in N(v_{0})$;
    \end{enumerate}
    otherwise, $\Delta \left( \{ (b_{0}, v_{0}), (b_{1}, v_{0}) \} \right) = 0$.

    Next, we define the function $A: \mathcal{V} \to \Set_{\le 2}(\mathcal{V})$ as follows:
    For each $(b, v) \in \mathcal{V}$,
    \begin{align*}
        A( (b, v) ) := \begin{cases}
            \{ (b, u) : u \in N(v) \} & \text{ if } |N(v)| = 2; \\
            \{ (b, u), (1 - b, v) \} & \text{ if } |N(v)| = 1, \text{ where } u \in N(v) \setminus \{ v \}; \\
            \emptyset & \text{ otherwise.}
        \end{cases}
    \end{align*}

    Finally, we define the rank function $R: \Set_{\le 3}(\mathcal{V}) \to \intrange{0}{3}$ as follows:
    For each subset $X \subseteq \mathcal{V}$,
    we define $R(X) := 2$ if there are two distinct vertices $(b_{0}, v_{0})$ and $(b_{1}, v_{1})$ in $X$ such that $b_{0} \neq b_{1}$; 
    otherwise, but if $X$ is not empty, we define $R(X) = 1$; otherwise (i.e., if $X$ is empty), we define $R(X) = 0$.

    We define $\sigma^{*}$ as the set $\{ (0, v^{*}), (1, v^{*}) \}$.
    Since the node $v^{*}$ is the known leaf for the original \Leaf instance, it is not hard to see that $\Delta(\sigma^{*}) \neq 0$ and $R(\sigma^{*}) = 2$.
    Thus, the room $\sigma^{*}$ is the known independent set.

    We complete the constructing the reduced $1$-\AIRPM instance.
    It is easy to see that our reduction can be computed in polynomial time.
    What remains is to prove that we can obtain a solution to the original \Leaf instance from every solution to the reduced $1$-\AIRPM instance.

    We first observe that there is no violation in the reduced $1$-\AIRPM instance.
    Consider any set $x = \{ (b_{0}, v_{0}), (b_{1}, v_{1}) \}$ satisfying that $\Delta(x) \neq 0$.
    There are two cases.
    In the first case where $b_{0} \neq b_{1}$, $v_{0} = v_{1}$, and $|N(v_{0})| = 1$, for each facet $\{ (b_{i}, v_{i}) \}$, the function $A( \{ (b_{i}, v_{i}) \} )$ outputs the set $\{ (b_{i}, u), (1-b_{i}, v_{i}) \}$, where $u$ is the node in $N(v_{i}) \setminus \{ v_{i} \}$.
    It is not hard to see that $\{ (b_{i}, v_{i}), (1 - b_{i}, v_{i}) \} = x$.
    Since $u \in N(v_{i})$ and $v_{i} \in N(u)$, it holds that $\Delta(\{ (b_{i}, v_{0}), (b_{i}, u) \}) \neq 0$.

    On the other hand, in the second case where $b_{0} = b_{1}$, $v_{0} \neq v_{1}$, $v_{0} \in N(v_{1})$ and $v_{1} \in N(v_{0})$, we also have two cases: For each facet $\{ (b_{i}, v_{i}) \}$, $N(v_{i})$ contains two nodes or one node.
    When $|N(v_{i})| = 2$, every node $u \in N(v_{i})$ satisfies $v_{i} \in N(u)$, and the function $A((b_{i}, v_{i})$ outputs the set $\{ (b_{i}, u) : u \in N(v_{i}) \}$.
    Hence, it holds that $\Delta( \{ (b_{i}, v_{i}), (b_{i}, u) \}) \neq 0$ for each $u \in N(v_{i})$.
    On the other hand, when $|N(v_{i})| = 1$, the function $A((b_{i}, v_{i}))$ outputs the set $\{ (b_{i}, u), (1 - b_{i}, v_{i} ) \}$, where $u \in N(v_{i})$.
    From the above argument, there are no second, third, and fourth types of solutions to $1$-\AIRPM.

    Next, we observe that there are no violations for the rank function.
    By definition, it is not hard to see that the following three conditions hold:
    \begin{enumerate}
        \item For every subset $X$, $R(X) \le |X|$;
        \item for every subset $X$ and for each vertex $e$, $R(X) \le R(X \cup \{ e \}) \le R(X) + 1$; and
        \item For every non-empty subset $X$, $R(X) > 0$.
    \end{enumerate}
    What remains is to show that for every subset $X$ and for all two elements $e_{0}$ and $e_{1}$, $R(X \cup \{ e_{0} \}) = R(X \cup \{ e_{1} \}) = R(X)$ implies $R(X \cup \{ e_{0}, e_{1} \}) = R(X)$.
    We consider any triple $(X, e_{0}, e_{1})$ such that $R(X \cup \{ e_{0}, e_{1} \}) \neq R(X)$, where $X \subseteq \mathcal{V}$ and $e_{0}, e_{1} \in \mathcal{V}$.
    If $X$ is empty, for each $i \in \{ 0, 1 \}$, then $R(X \cup \{ e_{i} \}) \neq R(X)$ since the set $X \cup \{ e_{i} \}$ is not empty; otherwise, we have a pair of elements $(b_{0}, v_{0}) \in X$ and $(b_{1}, v_{1}) \in \{ e_{0}, e_{1} \}$ such that $b_{0} \neq b_{1}$.
    This implies that at least one of $R(X \cup \{ e_{0} \}) \neq R(X)$ or $R(X \cup \{ e_{1} \}) \neq R(X)$ holds.
    Therefore, the function $R$ is a $d$-local rank function.

    From the above argument, every solution $\tau = \{ (b_{0}, v_{0}), (b_{1}, v_{1}) \}$ to the reduced instance satisfies that $\Delta(\tau) \neq 0$, $R(\tau) = 2$, and $\tau \neq \sigma^{*}$.
    Since $R(\tau) = 2$ and $\Delta(\tau) \neq 0$, it holds that $b_{0} \neq b_{1}$, $v_{0} = v_{1}$, and $|N(v_{0})| = 1$.
    These facts imply that the node $v_{0}$ is a solution to the original \Leaf instance since $\tau \neq \sigma^{*}$.
\end{proof}

\subsubsection{Proof of \cref{Lemma:PPA-Memnbership}} \label{Proof:PPA-Membership}
Let $\mathcal{I} := \langle \Delta \colon \Set_{\le d + 1}(\mathcal{V}) \to \intrange{-1}{+1}; A \colon \Set_{\le d}(\mathcal{V}) \to \Set_{\le 2\kappa}(\mathcal{V}); R \colon \Set_{\le 2d+1}(\mathcal{V}) \to \intrange{0}{d+1}; \sigma^{*} \rangle$ be an instance of $(d, \kappa)$-\AIRPUC, where we denote by $\mathcal{V} := \{ 0, 1 \}^{n}$ the set of vertices for the original $(d, \kappa)$-\AIRPUC instance.
We now construct an instance $\mathcal{J} := \langle N \colon \mathcal{U} \to \Set_{\le 2\kappa}(\mathcal{U}); v^{*} \rangle$ of \Odd, where $\mathcal{U}$ denotes a set of vertices.

The set $\mathcal{U}$ contains all $d$-simplices of the original $(d, \kappa)$-\AIRPUC instance.
We define $\mathcal{U} := (\{ 0, 1 \}^{n})^{d+1}$, i.e., the set of sequences of $(d+1)$ strings in $\{ 0, 1 \}^{n}$.
We say that a string $(x_{0}, x_{1}, \dots, x_{d})$ in $\mathcal{U}$ is feasible if the strings $x_{0}, x_{1}, \dots, x_{d}$ in $\{ 0, 1 \}^{n}$ are sorted in lexicographic order and pairwise distinct.

Because we are interested in non-trivial instances, we can assume that $R(\sigma_{< i}^{*}) = i$ for each $i \in \intrange{0}{d+1}$, without loss of generality.
If $R(\sigma_{< i}^{*}) \neq i$ holds for some $i$, then we efficiently obtain a solution to the $(d, \kappa)$-\AIRPUC instance as follows: 
We obtain a fourth-type solution if $R(\sigma_{< i}) > i$.
Otherwise, if $R(\sigma_{< i}) < i$, then we check whether $R(\sigma_{< j}^{*}) \le R(\sigma_{< j}^{*} \cup \{ \sigma_{j}^{*}\}) \le R(\sigma_{< j}^{*}) + 1$ for each $j \ge i$.
Since $R(\sigma^{*}) = d + 1$, some $j \ge i$ must satisfy $R(\sigma_{< j}^{*} \cup \{ \sigma_{j}^{*}\}) > R(\sigma_{< j}^{*}) + 1$. Thus, we obtain a fifth-type solution.
These verification procedures are run in polynomial time.

We define the label function $L: \mathcal{V} \to \intrange{0}{d}$ as follows:
For each vertex $v \in \mathcal{V}$, $L(v)$ is the minimum index $i \in \intrange{0}{d}$ satisfying $v \in \cl_{R}(\sigma_{< i+1}^{*}) \setminus \cl_{R}(\sigma_{< i}^{*})$ if such an index $i$ exists; otherwise, $L(v) = d$.
It is not hard to see that the label function $L$ can be computed in polynomial time.
We say that a set $\sigma$ of $\mathcal{V}$ with $\Delta(\sigma) \neq 0$ is active if some facet $\sigma_{- i}$ of $\sigma$ satisfies that $L(\sigma_{-i}) := \{ L(v) : v \in \sigma_{-i} \} = \intrange{0}{d-1}$.

We define the function $N: \mathcal{U} \to \Set_{\le 2\kappa}(\mathcal{U})$ as follows:
For every $x = (x_{0}, x_{1}, \dots, x_{d})$, if $x$ is infeasible or inactive, $N(x)$ outputs the empty set; otherwise, for each facet $x_{-i}$ satisfying $L(x_{-i}) = \intrange{0}{d-1}$, $N(x)$ contains every set $x_{- i} \cup \{ y \}$ with $\Delta(x_{-i} \cup \{ y \}) \neq 0$, where $y \in \overline{A(x_{-i})}$.
In other words, $N(x)$ contains all other rooms that have the set $x_{-i}$ satisfying $L(x_{-i}) = \intrange{0}{d-1}$ as a wall than $x$.
It is not hard to see that there is a polynomial-time algorithm to compute the function $N$.

Finally, we set the known odd-degree node $v^{*}$ as the known independent set $\sigma^{*}$.

We complete constructing the reduced \Odd instance.
It is not hard to see that our reduction can be computed in polynomial time.
What remains is to prove that we can efficiently obtain a solution to the original $(d, \kappa)$-\AIRPUC from every solution to the reduced \Odd instance.

Suppose that we obtain a pair of distinct nodes $x$ and $y$ in $\mathcal{U}$ such that $y \in N(x)$ and $y \notin N(x)$.
By the definition of $N$, it holds that $\Delta(x) \neq 0 \neq \Delta(y)$, and there is a pair of facets $x_{-i}$ and $y_{-j}$ such that $x_{-i} = y_{-j}$ and $L(x_{-i}) = \intrange{0}{d-1}$.
Since $x_{i} \neq y_{j}$ and $x \notin N(y)$, the vertex $x_{i}$ does not belong to $A(x_{-i})$.
Therefore, the set $x$ is a second-type solution to $\mathcal{I}$.

Suppose that we obtain a node $x = \{ x_{0}, x_{1}, \dots, x_{d} \}$ in $\mathcal{U}$ such that $|N(x)|$ is odd.
In this case, $x$ satisfies $\Delta(x) \neq 0$, and is active.
Without loss of generality, we assume that $L(x_{i}) = i$ for each $i \in \intrange{0}{d-1}$.
We first check whether the set $\overline{A(x_{-i})}$ is empty or contains a vertex $y$ such that $\Delta(x_{-i} \cup \{ y \}) = 0$ for each facet $x_{-i}$ of $x$.
If such a facet exists, then we immediately obtain a solution to the original instance $\mathcal{I}$.
In the following, we suppose that such a facet does not exist.

There are two cases where $L(x_{d}) = d$ or not.
First, we consider the case where $L(x_{d}) < d$.
In this case, we have another facet $x_{-i}$ such that $L(x_{-i}) = \intrange{0}{d-1}$.
Since $|N(x)|$ is odd, the pair of two facets $x_{-i}$ and $x_{-d}$ satisfies that $\left| \overline{A(x_{-i})} \right| + \left| \overline{A(x_{-d})} \right|$ is odd.
This implies that we obtain a solution to $\mathcal{I}$.

Next, we consider the case where $L(x_{d}) = d$.
We immediately obtain a solution to the original $(d, \kappa)$-\AIRPUC instance $\mathcal{I}$ when $R(x) \ge d + 1$ or $R(\{ x_{d} \}) = 0$.
In the rest of this proof, we assume $R(x) \le d$ and $R(\{ x_{d} \}) > 0$.
We will show that we can find a violation of the rank function efficiently.

Before providing a procedure to find a violation of the rank function, we prove two properties of the function $R$ that help us to find a solution.

\begin{proposition} \label{Prop:ViolationFromMonotonicity}
    If a pair of subsets $X \subseteq Y$ with $|Y| \le 2d + 1$ satisfies $R(X) > R(Y)$, then we can find a solution to $(d, \kappa)$-\AIRPUC in time in polynomial in $|X| + |Y|$.
\end{proposition}
\begin{proof}
    Consider $\{ y_{1}, y_{2}, \dots, y_{k} \} =Y \setminus X$, where we suppose that these elements $y_{1}, y_{2}, \dots, y_{k}$ are sorted in lexicographic order.
    For each $i \in \intrange{0}{k}$, we define $X_{i} := X \cup \{ y_{1}, y_{2}, \dots, y_{i} \}$.
    Note that $X_{0} = X$ and $X_{k} = Y$.

    For each $i = 1, 2, \dots, k$, we check whether $R(X_{i-1}) \le R(X_{i})$ and $R(X_{i}) \le R(X_{i-1}) + 1$.
    From our assumption that $R(X_{0}) > R(X_{k})$, there must exist an index $i$ such that $R(X_{i-1}) > R(X_{i})$.
    This implies that the set $X_{i-1}$ and the element $y_{i}$ form a solution of $(d, \kappa)$-\AIRPUC.

    It is not hard to see that the above sequence can find such an index in polynomial time.
\end{proof}

\begin{proposition} \label{Prop:ViolstionFromPreservation}
    If a subset $X$ and elements $e_{1}, e_{2}, \dots, e_{k}$ satisfy $|X| + k \le 2d + 1$ and the following two equations: $R(X \cup \{ e_{1} \}) = R(X \cup \{ e_{2} \}) = \cdots = R(X \cup \{ e_{k} \}) = R(X)$ and $R(X \cup \{ e_{1}, e_{2}, \dots, e_{k} \}) \neq R(X)$, then we can find a solution to $(d, \kappa)$-\AIRPUC in time in polynomial in $|X| + k$.
\end{proposition}
\begin{proof}
    Let denote $X_{i} := X \cup \{ e_{1}, e_{2}, \dots, e_{i} \}$ for each $i \in \intrange{0}{k}$, where $X_{0} = X$.
    For each $i = 1, 2, \dots, k-1$, we check whether $R(X_{i} \cup \{ e_{j} \}) = R(X_{i})$ for every $j > i$.

    Consider the smallest $i^{*}$ satisfying that $R(X_{i^{*}} \cup \{ e_{j} \}) \neq R(X_{i^{*}})$ for some $j > i^{*}$.
    Since $R(X_{i^{*} - 1} \cup \{ e_{i^{*}} \}) = R(X_{i^{*} - 1} \cup \{ e_{j} \}) = R(X_{i^{*} - 1})$, it holds that $R(X_{i^{*}} \cup \{ e_{j} \}) = R(X_{i^{*}-1} \cup \{ e_{i^{*}}, e_{j} \}) \neq R(X_{i^{*}}) = R(X_{i^{*} - 1})$.
    Therefore, the set $X_{i^{*}-1}$ and two elements $e_{i^{*}}$ and $e_{j}$ form a solution of $(d, \kappa)$-\AIRPUC.

    What remains is to prove that there must exist an index $i^{*}$ such that $R(X_{i^{*}} \cup \{ e_{j} \}) \neq R(X_{i^{*}})$ for some $j > i^{*}$.
    For the sake of contradiction, we assume that, for each $i \in \intrange{1}{k-1}$, it holds that $R(X_{i} \cup \{ e_{j} \}) = R(X_{i})$ for every $j > i$.
    Then, we obtain that \[ R(X) = R(X \cup \{ e_{1} \}) = R(X_{1} \cup \{ e_{2} \}) = \cdots = R(X_{k-1} \cup \{ e_{k} \}), \] where the first equality follows from the assumption.
    This implies that $R(X_{k}) = R(X)$, which contradicts the assumption that $R(X \cup \{ e_{1}, e_{2}, \dots, e_{k} \}) \neq R(X)$.

    It is not hard to see that our procedure can run in polynomial time.
\end{proof}

We are ready to provide an efficient procedure to find a solution to the original $(d, \kappa)$-\AIRPUC instance $\mathcal{I}$ from a set $x = \{ x_{0}, x_{1}, \dots, x_{d} \}$ such that $R(x) \le d$, $R(\{ x_{d} \}) > 0$, and $x_{i} \in \cl_{R}(\sigma_{< i+1}^{*}) \setminus \cl_{R}(\sigma_{< i}^{*})$ for each $i \in \intrange{0}{d-1}$.
Our procedure consists of six steps shown below. Each step can be computed in polynomial time. Hence, our procedure finds a solution to $\mathcal{I}$ in polynomial time.

\begin{description}
    \item [First Step] 
        For each $i \ge 0$ and for each $j > i$, we verify whether $x_{i} \in \cl_{R}(\sigma_{< j}^{*})$.
        We show that we can efficiently obtain a solution to $\mathcal{I}$ from a pair of $i < j$ such that $x_{i} \notin \cl_{R}(\sigma_{< j}^{*})$.
        Consider such a pair $i < j$, where $j$ is the smallest with respect to $i$, i.e, $x_{i} \in \cl_{R}(\sigma_{< j'}^{*})$ for any $i < j' < j$.
        In this case, it satisfies $R(\sigma_{< j-1}^{*} \cup \{ x_{i} \}) = j-1$ and $R(\sigma_{< j}^{*} \cup \{ x_{i} \}) = j + 1$.
        Therefore, the set $X := \sigma_{< j - 1}^{*} \cup \{ x_{i} \}$ and the element $\sigma_{j-1}^{*}$ form a solution to $\mathcal{I}$ since $R(X \cup \{ \sigma_{j-1}^{*}\}) > R(X) + 1$.
        In the rest of our procedure, we assume that $x_{i} \in \cl_{R}(\sigma_{< j}^{*})$ for each pair of $i < j$.
    \item [Second Step]
        Find the smallest $i$ such that $R(x_{< i} \cup \{ x_{i} \}) = i$.
        Since $R(x_{< 1}) > 0$ and $R(x) \le d$, we can find such an index $i$ or a violation of the rank function.
        In the rest of our procedure, we consider the smallest $i$ such that $R(x_{< i} \cup \{ x_{i} \}) = i$.
        Thus, it satisfies $R(x_{< j} \cup \{ x_{j} \}) = j + 1$ for every $j < i$.
    \item [Third Step]
        By our assumption, for each $j < i$, $x_{j} \in \cl_{R}(\sigma_{< i}^{*})$, which implies that $R(\sigma_{< i}^{*} \cup \{ x_{0} \}) = R(\sigma_{< i}^{*} \cup \{ x_{1} \}) = \cdots = R(\sigma_{< i}^{*} \cup \{ x_{i-1} \}) = R(\sigma_{< i}^{*})$.
        We verify whether $R(\sigma_{< i}^{*} \cup x_{< i}) = R(\sigma_{< i}^{*})$. If not, using \cref{Prop:ViolstionFromPreservation}, we can efficiently obtain a solution to $\mathcal{I}$.
        In the rest of our procedure, we assume that $R(\sigma_{< i}^{*} \cup x_{< i}) = R(\sigma_{< i}^{*})$.
    \item [Fourth Step]
        For each $j < i$, we check whether $R(x_{< i} \cup \{ \sigma_{j}^{*} \}) = R(x_{< i})$.
        Recall that $R(x_{< i}) = i = R(\sigma_{< i}^{*})$.
        Since $x_{< i} \cup \{ \sigma_{j} \} \subseteq x_{< i} \cup \sigma_{< i}^{*}$ for each $j < i$, we can efficiently find a solution to $\mathcal{I}$ if $R(x_{< i} \cup \{ \sigma_{j}^{*} \}) \neq R(x_{< i})$ from \cref{Prop:ViolationFromMonotonicity}.
        In the rest of our procedure, we assume that $R(x_{< i} \cup \{ \sigma_{j}^{*} \}) = R(x_{< i})$ for every $j < i$.
    \item [Fifth Step]
        Combining \cref{Prop:ViolstionFromPreservation} with $R(x_{< i} \cup \{ x_{i} \}) = R(x_{< i})$, we can obtain a solution to $\mathcal{I}$ if $R(x_{< i} \cup \sigma_{< i}^{*} \cup x_{i}) \neq R(x_{< i})$.
        In the rest of our procedure, we assume that $R(x_{< i} \cup \sigma_{< i}^{*} \cup x_{i}) = R(x_{< i})$.
    \item [Sixth Step]
        Since $i + 1 = R(\sigma_{< i}^{*} \cup \{ x_{i} \}) > R(x_{< i} \cup \sigma_{< i}^{*} \cup \{ x_{i} \}) = i$, we can efficiently obtain a solution to $\mathcal{I}$ by \cref{Prop:ViolationFromMonotonicity}.
\end{description}

\subsection{$\PPAD$-completeness of \AIRCOPUC} \label{Proof:MainResults02}
This section proves \cref{MainResults02}, i.e., the $\PPAD$-completeness of the problem $(d, \kappa)$-\AIRCOPUC, where $d \ge 1$ and $\kappa \ge 2$ are constant integers.
The key ideas of the proofs are almost the same as the proof of the $\PPA$-completeness of the problem $(d, \kappa)$-\AIRPUC shown in \cref{Proof:MainResults01} except for considering a consistent orientation on a puc.

We first prove that $(d, \kappa)$-\AIRCOPUC belongs to the class $\PPAD$, where $d \ge 1$ and $\kappa \ge 2$ are constant integers.
To prove this, we construct a polynomial-time reduction from $(d, \kappa)$-\AIRCOPUC to the problem \Imbalance whose $\PPAD$-completeness has been proven by \citeauthor{HG18} \cite{HG18}.

\begin{definition} \label{Def:Imbalance}
    The problem \Imbalance is defined as follows:
    Given two Boolean circuits $S, P \colon \{ 0, 1 \}^{n} \to \Set_{\le d}(\{ 0, 1 \}^{n})$ and a vertex $v^{*}$ in $\{ 0, 1 \}^{n}$ such that $|S(v^{*})| \neq |P(v^{*})|$, where $d$ is in $\poly(n)$, find one of the following:
    \begin{enumerate}[label = (\arabic*)]
        \item a node $v$ in $\{ 0, 1 \}^{n}$ such that $v \neq v^{*}$ and $|S(v)| \neq |P(v)|$;
        \item a pair of two nodes $u$ and $v$ in $\{ 0, 1 \}^{n}$ such that $u \in P(v)$ and $v \notin S(u)$; or
        \item a pair of two nodes $u$ and $v$ in $\{ 0, 1 \}^{n}$ such that $u \in S(v)$ and $v \notin S(u)$.
    \end{enumerate}
\end{definition}

\begin{theorem}[\citeauthor{HG18} \cite{HG18}]
    The problem \Imbalance is $\PPAD$-complete.
\end{theorem}

\begin{lemma}
    Let $d \ge 1$ and $\kappa \ge 2$ be constant positive integers.
    There is a polynomial-time reduction from $(d, \kappa)$-\AIRCOPUC to \Imbalance.
\end{lemma}
\begin{proof}
    Let $\mathcal{I}:= \langle \Delta \colon \Set_{< d+1}(\mathcal{V}) \to \intrange{-1}{+1}; A \colon \Set_{\le d}(\mathcal{V}) \to \Set_{\le \kappa}(\mathcal{V}); R \colon \Set_{\le 2d + 1}(\mathcal{V}) \to \intrange{0}{2d+1}; \sigma^{*} \rangle$ be an instance of $d$-\AIRCOPUC, where $\mathcal{V} = \{ 0, 1 \}^{n}$.
    Using \cref{Lemma:PPA-Memnbership}, we consider the reduced \Odd instance $\langle N \colon \mathcal{U} \to \Set_{\le 2\kappa}(\mathcal{U}); \sigma^{*} \rangle$ obtained from the instance $\mathcal{I}$, where $\mathcal{U}$ is the set of nodes.
    We modify this instance to an instance of \Odd.

    In the rest of this proof, we assume that every set $\sigma = \{ \sigma_{0}, \sigma_{1}, \dots, \sigma_{d} \}$ in $\mathcal{U}$ is sorted in lexicographic order.
    For every set $\sigma = \{ \sigma_{0}, \sigma_{1}, \dots, \sigma_{d} \}$ in $\mathcal{U}$, and for each integer $i \in \intrange{0}{d}$, we denote $\mathrm{Sort}(\sigma_{-i})$ by the sign of the permutation that rearranges elements in $\sigma_{-i}$ according to the label function $L$.
    Without loss of generality, we can assume that $\Delta(\sigma^{*}) \cdot (-1)^{d} = -1$. If not, we redefine the function $\Delta$ as $- \Delta(x)$ for every $x$.

    Consider any feasible and active room $\sigma = \{ \sigma_{0}, \sigma_{1}, \dots, \sigma_{d} \}$ in $\mathcal{U}$ that has two walls $\sigma_{-i}$ and $\sigma_{-j}$ that are also walls of the other rooms in $N(\sigma)$.
    We now show that $(-1)^{i} \cdot \mathrm{Sort}(\sigma_{-i}) = (-1) \cdot (-1)^{j} \cdot \mathrm{Sort}(\sigma_{-j})$.
    From our assumption, two vertices $\sigma_{i}$ and $\sigma_{j}$ have the same label $k$ by the function $L$.
    The sign of the permutation that rearranges \[ (\sigma_{i}, \sigma_{i_{0}}, \sigma_{i_{1}}, \dots, \sigma_{i_{d-1}}) \] into \[ (\sigma_{i_{k}}, \sigma_{i_{0}}, \dots, \sigma_{i_{k-1}}, \sigma_{i}, \sigma_{i_{k+1}}, \dots, \sigma_{i_{d-1}}) \]
    is equal to $(-1)^{2k + 1}$, where $\sigma_{i_{\ell}}$ means $L(\sigma_{i_{\ell}}) = \ell$.
    Therefore, we obtain that $(-1)^{i} \cdot \mathrm{Sort}(\sigma_{-i}) = (-1)^{2k+1} \cdot (-1)^{j} \cdot \mathrm{Sort}(\sigma_{-j}) = (-1) \cdot (-1)^{j} \cdot \mathrm{Sort}(\sigma_{-j})$.

    Let $\sigma = \{ \sigma_{0}, \sigma_{1}, \dots, \sigma_{d} \}$ be the set in $\mathcal{U}$.
    For each $\star \in \{ +, - \}$, we denote $w^{\star}(\sigma)$ by the set of walls $\sigma_{-i}$ of the room $\sigma$ such that the orientation induced on $\sigma_{-i}$ by $\sigma$ is equal to $\star 1$, i.e., 
    \[ w^{\star}(\sigma) := \left\{ \sigma_{-i} : 0 \le i \le d \text{ and } \Delta(\sigma) \cdot (-1)^{\mathrm{pos}^{\sigma}_{\prec_{lex}}(\sigma_{i})} \cdot \mathrm{Sort}(\sigma_{-i}) = \star 1 \right\}.  \]
    We define the function $S \colon \mathcal{U} \to \Set_{\le \kappa}(\mathcal{U})$ as follows:
    If there is at least one room in $N(\sigma)$ that shares the wall in $w^{-}(\sigma)$ with $\sigma$, then 
    \[ S(\sigma) := \bigcup_{\sigma_{-i} \in w^{-}(\sigma)} \left\{ \tau \in N(\sigma) : \sigma_{-i} \subsetneq \tau \text{ and } \Delta(\tau) \cdot (-1)^{\mathrm{pos}^{\tau}_{\prec_{lex}}(\tau_{i})} \cdot \mathrm{Sort}(\sigma_{-i}) = +1 \right\}, \] 
    where $\tau_{i}$ is the unique vertex in $\tau \setminus \sigma_{-i}$; otherwise, $S(\sigma) = \sigma$.
    Similarly, we define the function $P \colon \mathcal{U} \to \Set_{\le \kappa}(\mathcal{U})$ as follows:
    If there is at least one room in $N(\sigma)$ that share the wall in $w^{+}(\sigma)$ with $\sigma$, then 
    \[ P(\sigma) := \bigcup_{\sigma_{-i} \in w^{+}(\sigma)} \left\{ \tau \in N(\sigma) : \sigma_{-i} \subsetneq \tau \text{ and } \Delta(\tau) \cdot (-1)^{\mathrm{pos}^{\tau}_{\prec_{lex}}(\tau_{i})} \cdot \mathrm{Sort}(\sigma_{-i}) = -1 \right\}, \] 
    where $\tau_{i}$ is the unique vertex in $\tau \setminus \sigma_{-i}$; otherwise, $P(\sigma) = \sigma$.
    

    We complete constructing the reduced instance $\mathcal{J} := \langle S, P \colon \mathcal{U} \to \Set_{\le \kappa}(\mathcal{U}); \sigma^{*} \rangle$ of \Imbalance.
    It is not hard to see that our reduction can be computed in polynomial time.
    What remain is to prove that we can obtain a solution to the original instance $\mathcal{I}$ from every solution to the reduced instance $\mathcal{J}$.

    First, we consider the case where we obtain a pair of rooms $\sigma$ and $\tau$ in $\mathcal{U}$ such that $\tau \in S(\sigma)$ and $\sigma \notin P(\tau)$.
    This implies that $\tau \in N(\sigma)$ and $\sigma \notin N(\tau)$.
    Thus, we can efficiently obtain a solution to $\mathcal{I}$ since $\sigma$ is a solution to the reduced \Odd instance.
    From the same argument, we can efficiently obtain a solution to $\mathcal{I}$ since a pair of two rooms $\sigma$ and $\tau$ in $\mathcal{U}$ such that $\tau \in P(\sigma)$ and $\sigma \notin S(\tau)$.

    Next, we consider the case where we obtain a room $\sigma$ in $\mathcal{U}$ such that $|S(\sigma)| \neq |P(\sigma)|$.
    We now suppose that, for each room $\tau$ in $P(\sigma)$ (resp. in $S(\sigma)$), $\sigma$ belongs to $S(\tau)$ (resp. to $P(\tau)$); otherwise, we obtain a solution to the original instance $\mathcal{I}$ by the argument in the previous paragraph.
    We show that $S(\sigma) = s^{\neq}(\sigma, \sigma_{-i})$ and $P(\sigma) = s^{\neq}(\sigma, \sigma_{-j})$, where $\sigma_{-i} = \sigma \cap S(\sigma)$ and $\sigma_{-j} = \sigma \cap P(\sigma)$.
    It is not hard to see that $s^{\neq}(\sigma, \sigma_{-i}) \subseteq S(\sigma)$ and $s^{\neq}(\sigma, \sigma_{-j}) \subseteq P(\sigma)$.
    For each room $\tau$ in $S(\sigma)$, it holds that 
    \[ \Delta(\tau) \cdot (-1)^{\mathrm{pos}_{\prec{lex}}^{\tau}(\tau_{i})} \cdot \mathrm{Sort}(\sigma_{-i}) \neq \Delta(\sigma) \cdot (-1)^{\mathrm{pos}_{\prec_{lex}}^{\sigma}(\sigma_{i})} \cdot \mathrm{Sort}(\sigma_{-i}). \]
    Therefore, the room $\tau$ in $S(\sigma)$ is also in $s^{\neq}(\sigma, \sigma_{-i})$.
    Similarly, every room $\tau$ in $S(\sigma)$ also belongs to $s^{\neq}(\sigma, \sigma_{-j})$.
    Hence, the room $\sigma$ is a solution to the original instance $\mathcal{I}$ since there is a pair of two distinct walls $\sigma_{-i}$ and $\sigma_{-j}$ such that $|s^{\neq}(\sigma, \sigma_{-i})| \neq |s^{\neq}(\sigma, \sigma_{-j})|$.
\end{proof}

Let us move on to proving the $\PPAD$-hardness of $(d, \kappa)$-\AIRCOPUC, where $d \ge 1$ and $\kappa \ge 2$ are constant integers.
To prove this, we show the $\PPAD$-hardness of $d$-\AIRCOPM.
Our proof consists of the following two steps.
In the first step, we show a polynomial-time reduction from $d$-\AIRCOPM to $(d+1)$-\AIRCOPM, where $d$ is a positive integer.
In the second step, we show a polynomial-time reduction from \EndofLine to $1$-\AIRCOPM.

\begin{lemma}
    Let $d$ be a constant positive integer.
    There exists a polynomial-time reduction from $d$-\AIRCOPM to $(d+1)$-\AIRCOPM.
\end{lemma}
\begin{proof}
    Let $\mathcal{V}$ be a set of vertices for the original instance; and let $\mathcal{I} := \langle \Delta \colon \Set_{\le d+1}(\mathcal{V}) \to \intrange{-1}{+1}; A \colon \Set_{\le d}(\mathcal{V}) \to \Set_{\le 2}(\mathcal{V}); R \colon \Set_{\le 2d+1}(\mathcal{V}) \to \intrange{0}{2d+1}; \sigma^{*} \rangle$ be an instance of $d$-\AIRCOPM.
    We use almost the same approach shown in the proof of \cref{Lemma:IncreaseDimension} to construct a reduced instance of $(d+1)$-\AIRCOPM.
    The main differences are the number of additional vertices and the definition of the function $A'$.

    We add two additional vertices $v_{0}$ and $v_{1}$ to $\mathcal{V}$. We write $\mathcal{V}'$ for the set of vertices for the reduced instance.
    Let $\prec$ be denoted by the strict total order on vertices in $\mathcal{V}$; and we define the total order on $\mathcal{V'}$ as $v_{0} \prec v_{1} \prec v$ for each $v$ in $\mathcal{V}$.

    We first define the function $\Delta' \colon \Set_{\le d+2}(\mathcal{V}') \to \intrange{-1}{+1}$ as follows:
    For each subset $X \subseteq \mathcal{V}'$ with $|X| \le d + 2$, $\Delta'(X) := (-1)^{b} \cdot \Delta(X \cap \mathcal{V})$ if $X \setminus \mathcal{V} = \{ v_{b} \}$; otherwise, $\Delta'(X) := 0$.
    Next, we define the function $A' \colon \Set_{\le d+1}(\mathcal{V}') \to \Set_{\le 2}(\mathcal{V}')$ as follows:
    For each $X \subseteq \mathcal{V}'$ with $|X| \le d+1$,
    
    \begin{align*}
        A'(X) := \begin{cases}
            A(X \cap \mathcal{V}) & \text{ if } | X \cap \mathcal{V}| = d \text{ and } |X \setminus \mathcal{V}| = 1; \\
            \{ v_{0}, v_{1} \} & \text{ if } |X \setminus \mathcal{V}| = 0 \text{ and } \Delta(X) \neq 0;\\
            \emptyset & \text{ otherwise.}
        \end{cases}
    \end{align*}

    \noindent
    Finally, we define the function $R' \colon \Set_{\le 2d + 3}(\mathcal{V}') \to \intrange{0}{2d+3}$ as follows:
    For each $X \subseteq \mathcal{V}'$ with $|X| \le 2d + 3$,

    \begin{align*}
        R'(X) := \begin{cases}
            R(X \cap \mathcal{V}) + 1 & \text{ if } v_{1} \in X; \\
            |X \setminus \mathcal{V}| & \text{ if } v_{1} \notin X \text{ and } X \cap \mathcal{V} = \emptyset \\
            R(X \cap \mathcal{V}) & \text{ otherwise.}
        \end{cases}
    \end{align*}

    \noindent
    We set $\hat{\sigma}^{*}$ as $\sigma^{*} \cup \{ v_{1} \}$.
    Since $\sigma^{*}$ satisfies that $\Delta(\sigma^{*}) \neq 0$ and $R(\sigma^{*}) = d + 1$, $\hat{\sigma}^{*}$ satisfies $\Delta'(\hat{\sigma}^{*}) \neq 0$ and $R'(\hat{\sigma}^{*}) = R(\sigma^{*}) + 1 = d + 2$.
    Thus, the room $\hat{\sigma}^{*}$ is independent with respect to $R'$.

    We complete constructing the reduced $(d+1)$-\AIRCOPM instance $\mathcal{I}' := \langle \Delta'; A'; R'; \hat{\sigma}^{*} \rangle$.
    It is not hard to see that our reduction can be computed in polynomial time.
    What remain is to prove that we can efficiently obtain a solution to the original insatnce $\mathcal{I}$ from every solution to the reduced instance $\mathcal{I}'$.

    From the same argument shown in the proof of \cref{Lemma:IncreaseDimension}, we can efficiently obtain a solution to the original instance $\mathcal{I}$ from the first, fifth, sixth, seventh, or eighth types of solution to $\mathcal{I}'$.

    Let $x = \{ x_{0}, x_{1}, \dots, x_{d+1} \}$ be a $(d+2)$-set of $\mathcal{V}'$ such that $\Delta'(x) \neq 0$.
    By the definition of $\Delta'$, the set $x$ contains exactly one of $v_{0}$ and $v_{1}$; without loss of generality, we suppose that $x_{0} = v_{b}$, where $b \in \{ 0, 1 \}$.
    Thus, $\Delta(x_{0}) \neq 0$ holds.
    
    We first consider the case where some vertex $x_{i}$ in $x$ does not belong to $A'(x_{-i})$.
    By the definition of $A'$, the vertex $x_{0}$ belongs to $A'(x_{-0})$.
    Hence, there is an integer $i \in \intrange{1}{d+1}$ such that $x_{i}$ does not belong to $A'(x_{-i})$.
    Again, by the definition of $A'$, $A'(x_{-i}) = A(x_{-i} \cap \mathcal{V})$.
    This implies that $x_{-0}$ is a solution to the original instance $\mathcal{I}$.

    Next, we consider the case where, for some facet $x_{-i}$, the set $\overline{A'(x_{-i})}$ has either no vertex or a vertex $y$ such that $\Delta'(x_{-i} \cup \{ y \}) = 0$.
    By the definition of $A'$, it is easy to see that such an index $i$ is positive.
    Thus, $A'(x_{i}) = A(x \cap \mathcal{V}) = A(x \setminus \{ x_{0}, x_{i} \})$ holds.
    Therefore, $x_{-0}$ is a solution to the original instance $\mathcal{I}$.

    Consider the case where there are two walls $x_{-i}$ and $x_{-j}$ of $x$ such that $\left| \overline{A'(x_{-i})} \right| + \left| \overline{A'(x_{-j})} \right|$ is odd.
    Note that $0 \le \left| \overline{A'(x_{-i'})} \right| \le 1$ for every $i' \in \intrange{0}{d+1}$.
    Therefore, either $\overline{A'(x_{-i})}$ or $\overline{A'(x_{-j})}$ is the empty set; without loss of generality, we suppose that $\overline{A'(x_{-i})}$ is empty.
    Since $A'(x_{-0}) = \{ v_{0}, v_{1} \}$, it holds that $i \in \intrange{1}{d+1}$.
    From the above argument, the set $x_{-0}$ is a solution to $\mathcal{I}$.
    
    Let $\sigma = \{ \sigma_{0}, \sigma_{1}, \dots, \sigma_{d+1} \}$ and $\tau = \{ \tau_{0}, \tau_{1}, \dots, \tau_{d+1} \}$ be a pair of $(d+2)$-sets such that $\Delta(\sigma) \neq \Delta(\tau)$ and $\Delta(\sigma) \cdot (-1)^{i} = \Delta(\tau) \cdot (-1)^{j}$ for the shared facet $\sigma_{-i} = \tau_{-j}$, where the elements in $\sigma$ and $\tau$ are sorted in total order, i.e., $\sigma_{0} \prec \sigma_{1} \prec \cdots \prec \sigma_{d+1}$ and $\tau_{0} \prec \tau_{1} \prec \cdots \prec \tau_{d+1}$.

    By the definitions of $\Delta'$ and the strict total order $\prec$, we know that both $\sigma_{0}$ and $\tau_{0}$ belong to the set $\{ v_{0}, v_{1} \}$.
    We first suppose that $\sigma_{0} \neq \tau_{0}$. 
    Thus, the shared facet is $\sigma_{-0} = \tau_{-0}$.
    In particular, $\sigma \cap \mathcal{V} = \tau \cap \mathcal{V}$.
    Without loss of generality, we assume that $\sigma_{0} = v_{0}$.
    Then, it holds that $\Delta'(\sigma) \cdot (-1)^{0} = \Delta(\sigma \cap \mathcal{V}) \neq (-1) \cdot \Delta(\tau \cap \mathcal{V}) = \Delta(\tau) \cdot (-1)^{0}$, which is a contradiction.
    Therefore, it satisfies that $\sigma_{0} = \tau_{0} = v_{b}$ for some $b \in \{ 0, 1 \}$.

    We suppose that the sets $\sigma$ and $\tau$ share the facet $\sigma_{-i} = \tau_{-j}$, where $i, j \in \intrange{1}{d+1}$.
    It satisfies that $\Delta'(\sigma) \cdot (-1)^{i} = (-1)^{b} \cdot \Delta(\sigma \cap \mathcal{V}) \cdot (-1)^{i} = (-1)^{b} \cdot \Delta(\tau \cap \mathcal{V}) \cdot (-1)^{j} = (-1)^{b} \cdot \Delta'(\tau)$. This implies that $\Delta(\sigma \cap \mathcal{V}) \cdot (-1)^{i} = \Delta(\tau \cap \mathcal{V}) \cdot (-1)^{j}$. Hence, the pair of sets $\sigma \cap \mathcal{V}$ and $\tau \cap \mathcal{V}$ is a solution to the original instance $\mathcal{I}$.
\end{proof}

The next lemma proves the $\PPAD$-hardness of $1$-\AIRCOPM.
We can regard an orientatable $1$-weak pseudo-manifold as a family of directed cycles.
Recall that \EndofLine is the problem of finding a sink or another source in the digraph whose nodes have in-degree and out-degree at most one.
We create a copy of the given digraph in reverse direction. After that, we add arcs from a sink in the original graph to its copy and from a sink in the copy graph to its original one.
Then, we obtain a family of directed cycles.

Using the same approach as shown in the proof of \cref{Lemma:PPA-hardness}, we define a partition matroid on the nodes of the above directed cycles.
We partition all nodes of them into two groups: One is the set of original nodes; and the other is the set of copies.
Thus, for each non-empty subset of nodes, we define the rank function as follows: It returns two if the subset contains at least one of nodes in the original graph and at least one of nodes in the copy one; otherwise, it returns one.
By construction, every independent room contains a node which is a source or sink in the original digraph.
This implies that we can obtain a solution to \EndofLine from an independent room other than the given one.

\begin{lemma}
    There is a polynomial-time reduction from \EndofLine to $1$-\AIRCOPM.
\end{lemma}
\begin{proof}
    We first observe the next proposition. The proof of the next proposition can be found in \cref{Proof:BasicPropertyPPAD}

    \begin{proposition} \label{Prop:BasicPropertyPPAD}
        Let $\mathcal{I} := \langle S, P \colon \{ 0, 1 \}^{n} \to \{ 0, 1 \}^{n}; v^{*} \rangle$ be an instance of \EndofLine.
        We have a polynomial-time reduction from $\mathcal{I}$ to another instance $\mathcal{I}' := \langle S', P' \colon \{ 0, 1 \}^{n} \to \{ 0, 1 \}^{n}; v^{*} \rangle$ of \EndofLine that satisfies the following two conditions: For every node $x$ in $\{ 0, 1 \}^{n}$,
        \begin{enumerate*}[label = (\roman*)]
            \item $S'(P'(x)) = x$ whenever $P'(x) \neq x$; and
            \item $P'(S'(x)) = x$ whenever $S'(x) \neq x$.
        \end{enumerate*}
    \end{proposition}

    Let $\mathcal{I} := \langle S, P \colon \{ 0, 1 \}^{n} \to \{ 0, 1 \}^{n}; v^{*} \rangle$ be an instance of $\EndofLine$.
    From \cref{Prop:BasicPropertyPPAD}, we can assume that, for every node $x$ in $\{ 0, 1 \}^{n}$, it holds that $S(P(x)) = x$ and $P(S(x)) = x$ whenever $P(x) \neq x$ and $S(x) \neq x$, respectively.
    We call a node $v$ in $\mathcal{V}$ a source and a sink if $S(P(v)) \neq v$ and $P(S(v)) \neq v$, respectively.
    For each pair of two distinct nodes $v_{0}$ and $v_{1}$ in $\mathcal{V}$, the node $v_{0}$ is called a neighbor to the node $v_{1}$ if one of $P(v_{0}) = v_{1}$ or $S(v_{0}) = v_{1}$ holds.
    
    We now construct the $1$-\AIRCOPUC instance $\mathcal{J} := \langle \Delta \colon \Set_{\le 2}(\mathcal{V}) \to \intrange{-1}{+1}; A \colon \mathcal{V} \to \Set_{\le 2}(\mathcal{V}); R \colon \Set_{\le 3}(\mathcal{V}) \to \intrange{0}{3}; \sigma^{*}) \rangle$, where $\mathcal{V} := \{ 0, 1 \} \times \{ 0, 1 \}^{n}$.
    Note that $(0, v_{0}) \prec_{lex} (1, v_{1})$ for every pair of nodes $v_{0}$ and $v_{1}$ in $\{ 0, 1 \}^{n}$.

    We first define the function $\Delta \colon \Set_{\le 2}(\mathcal{V}) \to \intrange{-1}{1}$ as follows:
    For every subset $x \subseteq \mathcal{V}$ with $|x| < 2$, $\Delta(x) := 0$.
    For each pair of two distinct vertices $(b_{0}, v_{1})$ and $(b_{1}, v_{1})$ in $\mathcal{V}$,
    \begin{align*}
        \Delta( \{ (b_{0}, v_{0}), (b_{1}, v_{1}) \}) := 
        \begin{cases}
            (-1)^{b_{0}} \cdot \chi[v_{0} \prec_{lex} v_{1}] & \text{ if } S(v_{0}) = v_{1}, P(v_{1}) = v_{0}, \text{ and } b_{0} = b_{1}; \\
            +1 & \text{ if } v_{0} = v_{1}, S(P(v_{0})) \neq v_{0}, \text{ and } b_{0} \neq b_{1}; \\
            -1 & \text{ if } v_{0} = v_{1}, P(S(v_{0})) \neq v_{0}, \text{ and } b_{0} \neq b_{1}; \\
            0 & \text{ otherwise,}
        \end{cases}
    \end{align*}
    where $\chi[v_{0} \prec_{lex} v_{1}] = +1$ if $v_{0} \prec_{lex} v_{1}$; otherwise, $\chi[v_{0} \prec_{lex} v_{1}] = -1$.

    Next, we define the function $A \colon \mathcal{V} \to \Set_{\le 2}(\mathcal{V})$ as follows:
    For every node $(b, v)$ in $\mathcal{V}$, 
    \begin{align*}
        A((b, v)) := 
        \begin{cases}
            \{ (b, P(v)), (b, S(v)) \} & \text{ if $v$ is neither a sink nor a source;} \\
            \{ (b, P(v)), (1-b, v) \} & \text{ if $v$ is a sink}; \\
            \{ (b, S(v)), (1-b, v) \} & \text{ if $v$ is a source.}
        \end{cases}
    \end{align*}
    
    We use the same function $R$ as used in the proof of \cref{Lemma:PPA-hardness}.
    Thus, for every set $X$ of $\mathcal{V}$, we define $R(X) := 2$ if $X$ contains two nodes $(b, v_{0})$ and $(1 - b, v_{1})$; otherwise, but if $X$ is not empty, we define $R(X) := 1$; otherwise (i.e., $X$ is empty), we define $R(X) := 0$.
    Finally, we set $v^{*}$ to be the set $\{ (0, v^{*}), (1, v^{*}) \}$.
    
    We complete constructing the reduced $1$-\AIRCOPM instance $\mathcal{J}$.
    It is not hard to see that our reduction can be computed in polynomial time.
    What remains is to prove that we can obtain, in polynomial time, a solution to the original instance $\mathcal{I}$ from every solution to the reduced instance $\mathcal{J}$.

    We first observe that the reduced instance $\mathcal{J}$ has no violation type of solutions.
    Our rank function $R$ actually computes a rank for the partition matroid on $\mathcal{V}$. Thus, there is no violation for the function $R$.
    For any room $\sigma = \{ (b_{0}, v_{0}), (b_{1}, v_{1}) \}$, there are two cases:
    \begin{enumerate}
        \item $b_{0} = b_{1}$, $v_{0} \neq v_{1}$, and $v_{0}$ is a neighbor of $v_{1}$; or
        \item $b_{0} \neq b_{1}$, $v_{0} = v_{1}$, and $v_{0}$ is a sink or a source.
    \end{enumerate}
    In the first case, for each $i \in \{ 0, 1 \}$, the set $A((b_{i}, v_{i}))$ contains the node $(b_{i}, v_{1-i})$ and $(b_{i}, v_{2})$, where $v_{2}$ is the other neighbor node with $v_{i}$. 
    In the second case, for each $i \in \{ 0, 1 \}$, the set $A((b_{i}, v_{i}))$ contains the node $(b_{1-i}, v_{1-i})$ and $(b_{i}, v_{2})$, where $v_{2}$ is the neighbor node with $v_{i}$.
    By the definition of the function $\Delta$, the set $\{ (b_{i}, v_{i}), (b_{i}, v_{2}) \}$ is also a room.
    Furthermore, $\left| \overline{A(\sigma_{-0})} \right| + \left| \overline{A(\sigma_{-1})} \right|$ is always positive even for every room $\sigma = \{ \sigma_{0}, \sigma_{1} \}$.

    Finally, we show that the function $\Delta$ forms a consistent orientation on a weak pseudo-manifold defined by the functions $\Delta$ and $A$.
    Consider any pair of two distinct rooms $\sigma$ and $\tau$ that share the vertex $(b, v)$.
    There are the following three cases:
    \begin{enumerate}
        \item $v$ is neither a sink nor a source;
        \item $v$ is a sink; and 
        \item $v$ is a source.
    \end{enumerate}
    Let $u_{S} = S(v)$ and $u_{P} = P(v)$.
    We first consider the case where $v$ is neither a sink nor a source.
    Then, we can write $\sigma = \{ (b, v), (b, u_{S}) \}$ and $\tau = \{ (b, v), (b, u_{P}) \}$ without loss of generality.
    By the definition of the function $\Delta$, it holds that 
    \begin{align*}
        \mathrm{ind}(\sigma, (b, v)) &= (-1)^{b} \cdot \chi[v \prec_{lex} u_{S}] \cdot (-1)^{\mathrm{pos}^{\sigma}((b, u_{S}))} = (-1)^{b + 1}, \\
        \mathrm{ind}(\tau, (b, v)) &= (-1)^{b} \cdot \chi[u_{P} \prec_{lex} v] \cdot (-1)^{\mathrm{pos}^{\tau}((b, u_{P}))} = (-1)^{b}.
    \end{align*}
    This implies that $\mathrm{ind}(\sigma, (b, v)) \neq \mathrm{ind}(\tau, (b, v))$.
    Next, we consider the case where $v$ is a sink. In this case, we can write $\sigma = \{ (b, v), (b, u_{P}) \}$ and $\tau = \{ (b, v), (1-b, v) \}$ without loss of generality.
    By the definition of the function $\Delta$, it holds that 
    \begin{align*}
        \mathrm{ind}(\sigma, (b, v)) &= (-1)^{b} \cdot \chi[u_{P} \prec_{lex} v] \cdot (-1)^{\mathrm{pos}^{\tau}((b, u_{P}))} = (-1)^{b}, \\
        \mathrm{ind}(\tau, (b, v)) &= (-1) \cdot (-1)^{\mathrm{pos}^{\tau}((1-b, v))} = (-1)^{b+1}.
    \end{align*}
    This implies that $\mathrm{ind}(\sigma, (b, v)) \neq \mathrm{ind}(\tau, (b, v))$.
    Finally, we consider the case where $v$ is a source. In this case, we can write 
    $\sigma = \{ (b, v), (b, u_{S}) \}$ and $\tau = \{ (b, v), (1-b, v) \}$ without loss of generality.
    By the definition of the function $\Delta$, it holds that 
    \begin{align*}
        \mathrm{ind}(\sigma, (b, v)) &= (-1)^{b} \cdot \chi[v \prec_{lex} u_{S}] \cdot (-1)^{\mathrm{pos}^{\sigma}(u_{S})} = (-1)^{b + 1}, \\
        \mathrm{ind}(\tau, (b, v)) &= (+1) \cdot (-1)^{\mathrm{pos}^{\tau}((1-b, v))} = (-1)^{b}.
    \end{align*}
    This implies that $\mathrm{ind}(\sigma, (b, v)) \neq \mathrm{ind}(\tau, (b, v))$.
    Therefore, we obtain $|s^{\neq}(\sigma, \sigma_{-0})| = |s^{\neq}(\sigma, \sigma_{-1})|$ for every room $\sigma = \{ \sigma_{0}, \sigma_{1} \}$.

    From the above argument, every solution to the reduced instance $\mathcal{V}$ is a set $\sigma = \{ (b_{0}, v_{0}), (b_{1}, v_{1}) \}$ such that $\sigma \neq \sigma^{*}$, $\Delta(\sigma) \neq 0$, and $R(\sigma) = 2$.
    Since $R(\sigma) = 2$ and $\Delta(\sigma) \neq 0$, it satisfies that $b_{0} \neq b_{1}$ and $v_{0} = v_{1}$.
    Furthermore, one of $P(S(v_{0})) \neq v_{0}$ or $S(P(v_{0})) \neq v_{0} \neq v^{*}$ holds.
    These facts imply that the node $v_{0}$ is a solution to the original \EndofLine instance.
\end{proof}


\section*{Acknowledgment}
\paragraph{Funding}
This work was supported by JSPS KAKENHI, Grant-in-Aid for Early-Career Scientists, Grant Number JP25K21155.

\paragraph{Use of Generative AI}
During the preparation of this work, the author used Claude (Anthropic; Opus 4.5) for brainstorming, organizing ideas, and assisting with literature search.
All suggestions obtained from the tool were critically examined by the author; all definitions, statements, and proofs were constructed and verified by the author, and all cited references were checked against the original sources.
The author takes full responsibility for the content of this paper.

\printbibliography

\appendix
\section{Omitted Proofs} \label{Sec:OmittedProofs}
\subsection{Proof of \cref{Prop:BasicPropetyPPA}} \label{Proof:BasicPropertyPPA}
Let $\mathcal{I} := \langle N \colon \{ 0, 1 \}^{n} \to \Set_{\le 2}(\{ 0, 1 \}^{n}); v^{*} \rangle$ be an instance of \Leaf.
Because we are interested in non-trivial instances, we can assume that $N(v^{*})$ contains a unique node $u$ such that $u \neq v^{*}$ and $v^{*} \in N(u)$.

Now, We construct another \Leaf instance $\mathcal{I}' := \langle N': \{ 0, 1 \}^{n} \to \Set_{\le 2}(\{ 0, 1 \}^{n}); v^{*} \rangle$ as follows:
For each node $x$ in $\{ 0, 1 \}^{n}$, we define $N'(x) := \{ y \in N(x) : x \in N(x) \}$.
By definition, it is not hard to see that each pair of two distinct nodes $x$ and $y$ in $\{ 0, 1 \}^{n}$ satisfies that $x \in N'(y)$ if and only if $y \in N'(x)$.
What remains is to prove that we can obtain a solution to $\mathcal{I}$ from every solution to $\mathcal{I}'$.

Suppose that we obtain a node $x$ in $\{ 0, 1 \}^{n} \setminus \{ v^{*} \}$ such that $|N'(x)|$ is odd.
If $|N(x)|$ is also odd, then $x$ is a solution to the original instance $\mathcal{I}$.
Otherwise, there is a node $y \in N(x)$ such that $x$ is not in $N(y)$ since $N'(x) \subsetneq N(x)$.
This implies that the pair of nodes $x$ and $y$ is a solution to $\mathcal{I}$.
Therefore, we can obtain a solution to the original instance in polynomial time.

\subsection{Proof of \cref{Prop:BasicPropertyPPAD}} \label{Proof:BasicPropertyPPAD}
Let $\mathcal{I} := \langle S, P \colon \{ 0, 1 \}^{n} \to \{ 0, 1 \}^{n}; v^{*} \rangle$ be an instance of \EndofLine.
We now construct another instance $\mathcal{I}' := \langle S', P' \colon \{ 0, 1 \}^{n} \to \{ 0, 1 \}^{n}; v^{*} \rangle$ as follows:
For each node $x$ in $\{ 0, 1 \}^{n}$, we define 
\begin{align*}
    S'(x) &:= \begin{cases}
        S(x) & \text{ if } S(x) \neq x \text{ and } P(S(x)) = x \\
        x & \text{ otherwise.}
    \end{cases} \\
    P(x) &:= \begin{cases}
        P(x) & \text{ if } P(x) \neq x \text{ and } S(P(x)) = x \\
        x & \text{ otherwise.}
    \end{cases}
\end{align*}

It is not hard to see that our reformulation can be computed in polynomial time.
By definition, every node $x$ in $\{ 0, 1 \}^{n}$ holds that $P'(S'(x)) = x$ and $S'(P'(x)) = x$ whenever $S'(x) \neq x$ and $P'(x) \neq x$, respectively.
What remains is show that we can obtain, in polynomial time, a solution to $\mathcal{I}$ from every solution to $\mathcal{I}'$.

First, we suppose that we obtain a node $x$ in $\{ 0, 1 \}^{n}$ such that $P'(S'(x)) \neq x$.
This implies that $S'(x) = x$. Hence, it satisfies that $S(x) = x$ or $P(S(x)) \neq x$. The latter case is a solution to the original instance $\mathcal{I}$.
Now, we consider the former case (i.e., $S(x) = x$). In this case, it must holds that $P(x) \neq x$ since $x \neq P'(S'(x)) = P'(x)$. Therefore, $x$ is a solution to $\mathcal{I}$ since $P(S(x)) = P(x) \neq x$.

Next, we suppose that we obtain a node $x$ in $\{ 0, 1 \}^{n}$ such that $S'(P'(x)) \neq x$.
This implies that $P'(x) = x$. Hence, it satisfies that $P(x) = x$ or $S(P(x)) \neq x$.
It is not hard to see that we obtain a solution to the original instance $\mathcal{I}$ when the latter case holds.
Now, we consider the former case (i.e., $P(x) = x$). In this case, it must holds that $S(x) \neq x$ since $x \neq S'(P'(x)) = S'(x)$. Therefore, $x$ is a solution to $\mathcal{I}$ since $S(P(x)) = S(x) \neq x$.

\end{document}